\documentclass[11pt]{article}
\usepackage[a4paper,margin=25mm]{geometry}
\usepackage[T1]{fontenc}
\usepackage{lmodern,amsmath,amssymb,mathtools,booktabs,microtype,xcolor}
\usepackage[colorlinks=true,allcolors=blue!55!black]{hyperref}
\newcommand{\SU}{\mathrm{SU}}
\newcommand{\Ad}{\operatorname{Ad}}
\newcommand{\tr}{\operatorname{tr}}
\newcommand{\Inv}{\operatorname{Inv}}
\newcommand{\dd}{\mathrm{d}}
\newcommand{\T}{\mathcal T}
\newcommand{\Om}{\mathcal O}
\newcommand{\bpsi}{\bar\psi}
\newcommand{\Hol}{\operatorname{Hol}}
\newcommand{\qb}{\mathcal Q}
\newcommand{\vb}{\mathcal V}
\title{\bfseries Two-colour \(\mathrm{QCD}_2\), Cartan geometry and baryon binding}
\author{S.~Voloshyn\\
\small Bogolyubov Institute for Theoretical Physics,\quad
National Academy of Sciences of Ukraine\\[-1mm]
\small Kyiv, Ukraine}
\date{}
\begin{document}
\maketitle
\vspace{-2em}
\begin{abstract}
We derive an exact character dual of two-dimensional \(\SU(2)\)
lattice gauge theory with staggered fermions, resolving the one-flavour
site tensor by Wigner \(9j\) recouplings. A unit adjoint axis gives an
exact link factorization into a tangent displacement and a
\(\mathrm{Spin}(2)\) rotation, with an explicit induced Haar measure.
Plaquette closure defects admit local insertions in the dual.
This rewriting preserves the background area. Replacing it by the
coframe area defines a distinct Cartan gravity deformation, whose
compact Poisson-sigma sector we quantize. The chemical potential
supplies a fugacity for every oriented quark winding. An exact
cylinder solution shows that the original Cartan Wilson loop retains
dilaton-position dependence at finite torsion coupling, obstructing
its identification with a topological BF Wilson line. We compute a
two-flavour static transfer spectrum for the projected topological
source model. Independently, a controlled fourth-order spatial-hopping
expansion of fixed-background Hamiltonian two-colour QCD gives the
mobile baryon dispersion and a flavour-singlet two-baryon bound state.
The latter lowers an upper bound on the onset chemical potential
below the one-baryon threshold. We also give the general-colour
Pieri projector and exhibit occupation sectors where complete colour
regrouping retains a negative weight on the torus, alongside positive
open-ladder sectors.
\end{abstract}

\section{Introduction}

The Ponzano--Regge representation of three-dimensional pure
\(\SU(2)\) lattice gauge theory expresses the Yang--Mills partition
function in gravitational spin-network variables with an additional
background-dependent weight \cite{ACSM,DP}. In three dimensions the
BF multiplier is a one-form and can serve as a coframe. In two
dimensions it is a scalar. The geometric variables used here instead
come from a reduction of the \(\SU(2)\) connection to the stabilizer
of an adjoint axis. The rotational and transverse pieces give a
connection and a coframe on the rank-two sector.

The translational part of a plaquette holonomy measures the failure
of transported displacements to close. This is the analogue of a
Burgers vector in the geometric theory of dislocations
\cite{Katanaev,SK}. The closure vector lies in the tangent plane, so
an in-plane edge-type defect is the closer elastic analogy. A screw
dislocation has its Burgers vector parallel to the dislocation line
and is detected by a circuit transverse to that line. In the
quark-coupled gauge model, a fundamental hop changes the allowed
electric flux across a link. Section~\ref{sec:cartan} gives the
continuum relation between the flux jump of an external line and the
torsion jump for a prescribed continuous axis.

The exact geometric rewriting retains the prescribed area form of
the gauge theory. Making the area dynamical changes the action and
defines the Cartan gravity model studied below. This distinction
also matters for matter observables: quantizing its compact
Poisson-sigma sector does not by itself quantize the full staggered
quark theory. We test the proposed line correspondence on a smooth
cylinder and find an explicit dependence of the original Cartan
Wilson loop on its relational position at nonzero torsion coupling.
The projected BF line amplitudes therefore describe a specified
topological source model; recovering the original quark lines requires
additional line or boundary data.

The two-flavour baryon calculation supplies a complementary test
directly in the gauge theory. A fourth-order spatial-hopping
expansion gives both the baryon band and a bound flavour singlet
in the two-baryon sector. Its energy per quark bounds the onset
chemical potential from above. This result is controlled at finite
lattice spacing and positive staggered mass; it does not determine
the many-body ground state or the continuum finite-density phase
diagram. These distinctions organize the comparison between the
exact dual, the dynamical-area deformation and their matter spectra.

\subsection{Related lattice and continuum constructions}

\paragraph{Character and Grassmann duals.}
Oeckl and Pfeiffer derive the pure-gauge character spin foam and its
two-dimensional reduction \cite{OP}. Cherrington couples a spin foam
to staggered fermion polymers and works out the three-dimensional
\(\SU(2)\) example with charged \(18j\) symbols \cite{Cherrington}.
Gagliardi and Unger obtain an exact dual from the power expansion of
the plaquette Boltzmann factor and generalized Weingarten integrals,
reorganized using decoupling-operator indices \cite{GU}. The
construction below expands whole plaquette weights in characters and
projects the exterior-power hopping factors directly in an orthonormal
spin basis. For the same two-colour staggered theory, Pai, Akiyama and
Todo construct a Grassmann tensor network for numerical renormalization
with a finite sampling of gauge links at finite gauge coupling
\cite{PAT}. A related network for reduced staggered fermions uses
gauge quadrature \cite{Reduced}. The representation sum below keeps
the Haar projection exact at each link.

\paragraph{Two-dimensional lattice gravity.}
The closest lattice gravity comparison is Asaduzzaman, Catterall and
Unmuth-Yockey \cite{ACU}. They formulate compact two-dimensional
gravity with square-lattice \(\SU(2)\) holonomies and an adjoint
dilaton, fix its direction in unitary gauge, and obtain a character
tensor network for the resulting plaquette action. They also include
a Yang--Mills plaquette term. Their pure gravitational weight uses a
single plaquette with a fixed matrix insertion after gauge fixing.
Here the gauge weight and the fundamental staggered hops are those
of two-colour QCD. The geometric deformation uses the square of a
transported displacement sum built from a shared site axis. The
lattice coframe and torsion literature also includes the link
construction of Menotti and Pelissetto \cite{MP}, the curvature and
torsion discretization of Chamseddine and Mukhanov \cite{CM}, and the
simplicial dislocation construction of Schmidt and Kohler \cite{SK}.
Asaduzzaman, Catterall and Samlodia couple K\"ahler--Dirac matter to
geometry by summing over triangulations of a disk \cite{ACS}.

\paragraph{Continuum gravity with torsion.}
The compact BF connection formulation gives the spherical Euclidean
Jackiw--Teitelboim sector on nondegenerate frames \cite{CPP}.
A fully discrete JT comparison is the noncompact BF formulation of
\"{O}zer and Filiz, which imposes bulk flatness and studies the boundary
holonomies \cite{OF}. The Katanaev--Volovich model has a dynamical
metric and an action quadratic in curvature and torsion \cite{KV}.
Gegenberg and Kunstatter obtain this structure by using the coframe
metric in a modified Yang--Mills action \cite{GK}. The Hodge operator
in the QCD rewriting below instead uses the prescribed background
area. Solodukhin studies a continuum Poincar\'e gravity model with
massless Dirac matter coupled to the gravitational variables
\cite{Solodukhin}. Here the staggered colour doublet continues to
couple to the full compact link reconstructed from the geometric
variables.

Sections~\ref{sec:dual}--\ref{sec:latticetorsion} give the character
dual, the exact Cartan change of variables and its torsion observables.
Sections~\ref{sec:grav}--\ref{sec:lines} give the compact continuum
quantization and the comparison of quark and gravitational line
operators at finite fugacity. Section~\ref{sec:mobile} returns to the
fixed-background Hamiltonian and computes the first kinetic and
binding corrections for two staggered species. Appendices~\ref{app:pieri}
and~\ref{sec:signs} extend the projector to general colour rank and
compare positivity and counterexamples on open lattices and on the torus.

\section{From the lattice action to the representation sum}
\label{sec:dual}

Take a finite square lattice with each unoriented link counted once
and with a common plaquette orientation. We allow open boundaries
and temporal antiperiodicity for the fermions. For one standard
staggered flavour\footnote{In the Euclidean lattice formulation,
flavour counts independent one-component staggered fields. In two
Euclidean dimensions each unrooted field has two continuum Dirac
tastes \cite{HH}. No root of the determinant is taken here.}
with quark chemical potential \(\mu\), let
\begin{align}
 Z_0(\mu) &=
 \int\prod_l\dd U_l\prod_p B_p(U_p)
       \int[\dd\bpsi\,\dd\psi]\,e^{S_F},\label{eq:Z0}\\
 S_F &=
 \sum_x m_x\bpsi_x\psi_x+
 \sum_{l=(x,y)}
   \left(a_l\bpsi_x U_l\psi_y+b_l\bpsi_yU_l^{-1}\psi_x\right),
 \\[-0.5ex]
 a_l&=h_\nu\eta_l e^{a_\tau\mu\delta_{\nu\tau}},
 \qquad b_l=-h_\nu\eta_l e^{-a_\tau\mu\delta_{\nu\tau}} .
 \label{eq:SF}
\end{align}
Here \(a_\tau\) is the temporal lattice step, \(U_l\) transports
from \(y\) to \(x\), \(\eta_l\) is the
staggered phase on a positive \(\nu\)-link, and any antiperiodic
fermion wrap sign is included in \(\eta_l\). The Grassmann measure
satisfies \(\int e^{\bpsi D\psi}=\det D\). The notation \(Z_F[U]\)
will denote the inner integral in Eq.~\eqref{eq:Z0}.

For a central plaquette weight \(B_p\), write
\begin{equation}
 B_p(U)=\sum_{j\in\frac12\mathbb Z_{\ge0}}w_p(j)\chi_j(U),\qquad
 w_p(j)=\int\dd U\,B_p(U)\overline{\chi_j(U)},\qquad d_j=2j+1 .
 \label{eq:weights}
\end{equation}
For \(B_p(U)=\exp[(\beta_p/2)\operatorname{Re}\tr U]\), the
\(\SU(2)\) Weyl integral gives
\(w_p(j)=2d_j I_{2j+1}(\beta_p)/\beta_p\), with the continuous
limit at \(\beta_p=0\). The heat-kernel weight is
\(w_p(j)=d_j\exp[-g^2A_pj(j+1)/2]\) for a face of background
area \(A_p\). At finite Wilson coupling or positive heat-kernel
time the spin sums converge absolutely. In particular the rapid
decay of \(w_p(j)\) dominates the polynomial dimension factors
of any fixed finite lattice. An absent face at an open boundary
carries spin zero and contributes no face weight.

\subsection{Exterior powers and the Haar projector}

Let \(A_k=\wedge^k\mathbb C^2\), for \(k=0,1,2\).
Its spin is \(s_k=0,\frac12,0\), respectively. For an increasing
colour list \(I\) let \(\bpsi_{x,I}\) denote the ordered product.
Anticommuting the \(\psi_y\)'s past the \(\bpsi_x\)'s gives
\begin{equation}
 \frac{(\bpsi_xU_l\psi_y)^k}{k!}
  =(-1)^{\binom{k}{2}}
    \sum_{|I|=|J|=k}
       \bpsi_{x,I}(\wedge^kU_l)_{IJ}\psi_{y,J}.
 \label{eq:wedge}
\end{equation}
The antisymmetrized matrix element is a minor of \(U_l\).
A two-quark hop is a colour singlet because \(\det U_l=1\).

Let \(k_l,r_l\) be the forward and backward occupations. The spins
\(j_L,j_R\) are on the two faces traversing \(l\) with and against
its orientation, respectively. At this link the matrix indices
form the representation
\begin{equation}
 {\cal H}_l=(V_{j_L}\otimes A_{k_l})\otimes
                         (V_{j_R}\otimes A_{r_l})^* .
 \label{eq:linkspace}
\end{equation}
In particular the inverse-link factors give the complex conjugate
matrix elements with their indices in the same endpoint order.
Haar integration is the orthogonal projector on
\(\Inv_{\SU(2)}{\cal H}_l\). To resolve it, let
\({\cal P}_k(j)\) be the spins in \(j\otimes s_k\) and define
\({\cal C}_l={\cal P}_{k_l}(j_L)\cap{\cal P}_{r_l}(j_R)\).
If \(C_{j,k}^t\) is the isometric Clebsch--Gordan inclusion
\(V_t\hookrightarrow V_j\otimes A_k\), an orthonormal invariant basis
and the projector are
\begin{align}
 I^l_t &=
  \frac1{\sqrt{d_t}}\sum_{u=-t}^t
   C_{j_L,k_l}^t|t,u\rangle\otimes
     \overline{C_{j_R,r_l}^t|t,u\rangle},
    \qquad t\in{\cal C}_l,\label{eq:Ilink}\\
 {\cal P}_l &=\sum_{t\in{\cal C}_l}I^l_t(I^l_t)^\dagger .
 \label{eq:Pexplicit}
\end{align}
The rank is at most two. This follows from the multiplicity-free
decomposition \(j\otimes\tfrac12=(j-\tfrac12)\oplus(j+\tfrac12)\),
omitting a negative spin, and from Schur orthogonality.

\subsection{The Grassmann contraction at a site}

Fix total orders on links and sites. On a link with forward lists
\(I,J\) and backward lists \(K,L\), in the order from Eq.~\eqref{eq:wedge},
put the two tail factors before the two head factors,
\[
 \bpsi_{x,I}\psi_{y,J}\bpsi_{y,K}\psi_{x,L}
   =(-1)^{r_l}(\bpsi_{x,I}\psi_{x,L})
                    (\bpsi_{y,K}\psi_{y,J}).
\]
Stably sort the endpoint pairs by site. Write
\(\sigma_{\rm ord}\) for the resulting graded sign. Explicitly,
each inversion of two endpoints contributes \((-1)^{p_lp_{l'}}\),
where \(p_l=(k_l+r_l)\bmod 2\) is the parity of either half-link.

At a site, let \(A_i,B_i\) be the bar and unbarred colour lists
from the incident half-links in stable order, and set
\(a_i'=|A_i|\), \(b_i'=|B_i|\). The exact site integral is
\begin{align}
 {\cal F}_x(\{A_i,B_i\})&=
   \sum_{M\subseteq\{1,2\}}m_x^{s}(-1)^{E_x}
          \epsilon_{M A_1\cdots A_d}\epsilon_{M B_1\cdots B_d},
   \qquad s=|M|,\nonumber\\
 E_x&=1+\binom{s}{2}
            +s\sum_i a_i'+\sum_{i<j} b_i'a_j' .
 \label{eq:sitefermion}
\end{align}
The epsilon vanishes unless its list has length two.
The exponent counts the local bar-unbar crossings, including the
Grassmann normalization. Both total list lengths must equal \(2-s\).
Insert \(I^l_t\) at each tail and \(\overline{I^l_t}\) at each head.
At a head the site colour lists \((K,J)\) enter the conjugate
tensor in its forward--backward matrix order \((J,K)\).
Identify the two magnetic indices at each plaquette corner and
contract the remaining colour lists with Eq.~\eqref{eq:sitefermion}.
Thus the numerical site tensor is
\begin{equation}
 {\cal V}_x=
  \sum_{\{g_{p,x}\},\,\{A_i,B_i\}}
    {\cal F}_x(\{A_i,B_i\})
       \prod_{l\ni x} I_{t_l}^{l,x}
          \bigl(\{g_{p,x}:p\ni l\}; A_l,B_l\bigr),
 \label{eq:siteV}
\end{equation}
where \(I^{l,x}_{t_l}\) is the endpoint tensor with the just stated
argument order. Boundary corner indices have dimension one on absent
faces. Expanding Eq.~\eqref{eq:Z0} and performing these contractions gives
\begin{equation}
 Z_0=\sum_{\{j_p,k_l,r_l,t_l\}}
  \sigma_{\rm ord}\prod_p w_p(j_p)
  \prod_l a_l^{k_l}b_l^{r_l}
       (-1)^{\binom{k_l}{2}+\binom{r_l}{2}+r_l}
  \prod_x {\cal V}_x ,
 \qquad t_l\in{\cal C}_l .
 \label{eq:dualZ}
\end{equation}
The occupations range from zero to two. This numerical formula
also specifies all orientation phases of the recoupled form.

\subsection{The square-lattice \texorpdfstring{\(9j\)}{9j} coefficient}

Re-pair the factors at a link into
\((V_{j_L}\otimes V_{j_R}^*)\otimes(A_{k_l}\otimes A_{r_l}^*)\).
The matter spin \(q_l\) can be \(0,\frac12,1\), with spin one
requiring \(k_l=r_l=1\). Each allowed \(q_l\) has one invariant
coupling to the two face spins. For a single fundamental hop,
\begin{equation}
 j_R\in j_L\otimes\tfrac12,\qquad
 (\mathbf J_{j_L}+\mathbf J_{j_R^*}+\mathbf J_{1/2})I_l=0 .
 \label{eq:flux}
\end{equation}
The latter equation is the internal angular-momentum closure
condition on the link intertwiner.

Let \(j_1,j_2,j_3,j_4\) be the face spins cyclically around a bulk
site, and \(q_1,q_2,q_3,q_4\) the matter spins between consecutive
faces. The gauge and Grassmann tensors with four matter slots
open are invariant. Resolve their contraction with a basis of
normalized four-leg singlets \(H_s\) coupling
\((q_1,q_3)\) and \((q_4,q_2)\) to a common spin \(s\).
The gauge recoupling uses the overlap of the row and column
coupling schemes of \(j_1,j_2,j_4,j_3\) to \(s\),
\begin{equation}
 \left\langle (j_1j_2)q_1,(j_4j_3)q_3;s,m
  \,\middle|\,
  (j_1j_4)q_4,(j_2j_3)q_2;s,m\right\rangle
 =\sqrt{d_{q_1}d_{q_3}d_{q_4}d_{q_2}}
 \begin{Bmatrix}
 j_1&j_2&q_1\\ j_4&j_3&q_3\\ q_4&q_2&s
 \end{Bmatrix}.
 \label{eq:9j}
\end{equation}
This is the standard Condon--Shortley normalization with the
tensor factors placed in a common order. In this oriented drawing
the normalized trivalent singlets supply the inverse square roots
of the \(d_{q_i}\) and the \(H_s\) contraction takes the trace over
\(m\), divided by \(\sqrt{d_s}\). To translate a particular oriented
site into this drawing one uses the \(\SU(2)\) invariant pairing
\((-1)^{j-m}\delta_{m,-m'}\) on reversed legs, or directly
Eq.~\eqref{eq:siteV}. The remaining coefficient is the projection
of Eq.~\eqref{eq:sitefermion} onto \(H_s\).

For one flavour the four Grassmann generators per site restrict
the nonzero \(q\)'s to the patterns
\[
 (),\qquad (\tfrac12,\tfrac12),\qquad
 (1,\tfrac12,\tfrac12),\qquad (1,1),\qquad
 (\tfrac12,\tfrac12,\tfrac12,\tfrac12).
\]
Each singlet space is at most one-dimensional except the last,
which allows \(s=0,1\). Hence a site needs at most two \(9j\)
terms at fixed link matter spins. For several independent flavours,
one tensors their exterior powers at a link, includes the
multiplicities of the iterated spin couplings in
Eq.~\eqref{eq:Pexplicit}, and integrates the original local
Grassmann variables flavour by flavour in a fixed graded order.
The one-flavour bound of two terms is specific to the four
Grassmann generators.

\section{Exact link variables for Cartan geometry}
\label{sec:cartan}

Write \(R(U)=\Ad_U\) for the real adjoint rotation and
\(U_{yx}=U_{xy}^{-1}\). We use the plaquette and fermion weights of
Eq.~\eqref{eq:Z0} throughout the change of variables.

Assign a unit adjoint vector \(n_x\) to each site. It transforms as
\(n_x\mapsto R(g_x)n_x\). For an edge \(xy\), set
\(m_{xy}=R(U_{xy})n_y\). Let \(C_{xy}\in\SU(2)\) lift the shortest
rotation from \(n_x\) to \(m_{xy}\), with the lift near the identity at
zero angle. Define
\begin{equation}
 e_{xy}=\ell\log_{n_x}(m_{xy})\in T_{n_x}S^2,\qquad
 H_{xy}=C_{xy}^{-1}U_{xy},\qquad R(H_{xy})n_y=n_x .
 \label{eq:split}
\end{equation}
The spherical logarithm has length
\(\arccos(n_x\cdot m_{xy})\). Coincident endpoints give the zero vector.
Antipodes are a Haar-null set for the finite-coupling model. Under gauge
transformations \(e_{xy}\mapsto R(g_x)e_{xy}\) and
\(H_{xy}\mapsto g_xH_{xy}g_y^{-1}\). The reversed edge obeys
\(H_{yx}=H_{xy}^{-1}\) and
\(e_{yx}=-R(H_{xy}^{-1})e_{xy}\), since reversing the shortest
geodesic reverses its parallel-transported tangent.

At fixed \(n_x,n_y\), Eq.~\eqref{eq:split} is an almost-everywhere
factorization of \(U_{xy}\). Normalized Haar measure factors into normalized
sphere measure for \(m_{xy}\) and normalized \(\mathrm{Spin}(2)\) measure
on the fibre taking \(n_y\) to \(n_x\). This follows by disintegrating
Haar measure over \(\SU(2)/U(1)\). Thus the original gauge and quark
weights can be evaluated with \(U_{xy}=C_{xy}H_{xy}\), with the spin lift
retained in the fundamental hopping matrix.

In the integral with normalized site-axis measures we can rotate all
\(n_x\) to \(n_0=T_3\) by a gauge change of the links and fermions.
For every fixed axis assignment the change preserves both measures.
In this gauge \(H_{xy}\in\mathrm{Spin}(2)\) and \(e_{xy}\) is in the
open tangent disk \(|e_{xy}|<\pi\ell\). With
\(\theta=|e_{xy}|/\ell\) and \(T_a=-i\sigma_a/2\), the explicit link
map and induced measure are
\begin{equation}
 U_{xy}(e,H)=\exp\!\big[\ell^{-1}(n_0\times e_{xy})^a T_a\big]H_{xy},
 \qquad
 \dd U_{xy}=\frac{\sin\theta}{4\pi\ell^2\theta}\,
                  \dd^2e_{xy}\,\dd H_{xy}.
 \label{eq:Haargeometry}
\end{equation}
Here the unit axis in the cross product is represented as a vector
and \(\dd H\) is normalized Haar measure on the stabilizer.
The Jacobian is the normalized spherical area element in geodesic
polar coordinates. Inserting Eq.~\eqref{eq:Haargeometry} in
Eq.~\eqref{eq:Z0} gives a finite-spacing integral over coframes and
rotations with plaquette product \(\prod_{l\in\partial p}U_l(e,H)\).
The quark hop contains the full \(U_l(e,H)\) in the fundamental
representation. Its coupling therefore retains the original
staggered phases and the coset displacement.

The induced \(H_{xy}\) transports tangent vectors between the two planes.
For a loop \(p=(x_0,\ldots,x_4=x_0)\), use the based plaquette holonomies
\begin{align}
 H_{p,x_0}&=H_{01}H_{12}H_{23}H_{30},\\
 \T_{p,x_0}&=\sum_{i=0}^{3}
    R(H_{01}\cdots H_{i-1,i})\,e_{i,i+1}
      \in T_{n_{x_0}}S^2 .
 \label{eq:Cartan}
\end{align}
The transport product in the \(i=0\) term is the identity.
These are the rotation and translation parts of the composition
\((R(H),e)(R(H'),e')=(R(HH'),e+R(H)e')\), with oriented tangent frames
chosen for the intermediate planes. In a smooth limit of mesh size \(a\),
\(e_{x,x+\hat\mu}=\ell a D_\mu n+O(a^2)\) and \(H\) induces the
projected connection \(\nabla=P_nD_A\), where \(P_n\) projects onto
\(T_nS^2\). Indeed the infinitesimal generator of \(C\) is
\(n\times D_\mu n\), whose cross product with a tangent vector is
normal. Antisymmetrizing the two directional differences in the
transported sum therefore gives
\begin{equation}
 \T_{p,x}/a^2\longrightarrow
 (d_\nabla e)_{12}=\ell[F_{12},n],\qquad e=\ell D_A n .
 \label{eq:continuum}
\end{equation}
Here \(P_n[F_A,n]=[F_A,n]\). The coframe defines a metric on its
rank-two sector through the Gram matrix of the two outgoing
displacements, divided by \(a^2\). The integral includes degenerate
configurations.

\subsection{Curvature, background area and the flux defect}

In a local gauge adapted to \(n\), write
\[
 A=\omega T_3+\ell^{-1}(E^1 T_1+E^2 T_2),\qquad
 F_A^3=\dd\omega+\ell^{-2}E^1\wedge E^2 .
\]
The coframe \(e=\ell D_A n\) is a fixed quarter-turn of \(E\).
The transverse curvature has norm \(|T_E|/\ell\), with
\(T_E\) the torsion of \(E\) for the projected rotation connection.
Thus the continuum Yang--Mills action in these variables is
\begin{equation}
 S_{\rm YM}=\frac1{2g^2}\int\epsilon_0
 \left[
   \bigl(*_0(\dd\omega+\ell^{-2}E^1\wedge E^2)\bigr)^2
   +\ell^{-2}\sum_{a=1}^{2}\bigl(*_0T_E^a\bigr)^2
 \right].
 \label{eq:continuumYM}
\end{equation}
In the nondegenerate BF sector \(F_A=0\) gives zero torsion and
spherical Gaussian curvature \(K=\ell^{-2}\).
The term \(\ell^{-2}E^1\wedge E^2\) therefore survives in the
topological limit. In the first-order Yang--Mills action the
analogue of the \emph{aether} term is
\(\tfrac{g^2}{2}\int\epsilon_0\langle B,B\rangle\), where \(B\) is
the auxiliary adjoint scalar and \(\epsilon_0\) is the fixed
background area form \cite{DP,IM}. It produces the area-dependent
Casimir factor in the heat-kernel weight of Eq.~\eqref{eq:weights}.
The area and Hodge operator in Eq.~\eqref{eq:continuumYM} are
those of the background. Using the coframe metric instead gives
the kind of dynamical metric action considered in Refs.~\cite{KV,GK}.

The classical source equation of the undeformed gauge theory is
\(D_A\Phi=\mathcal J\), where \(\Phi=g^{-2}*_0F_A\) is the electric flux
scalar and \(\mathcal J\) is the dual colour current. To see the defect
mechanism, consider an idealized external line \(\Gamma\) carrying a
distributional normal current \(Q_\Gamma\delta(s)\,\dd s\), where \(s\)
is a transverse coordinate. In a common parallel frame across the line,
\(\Phi_+-\Phi_-=Q_\Gamma\). For a continuous axis \(n\) the continuum
torsion \(T=d_\nabla e\) in Eq.~\eqref{eq:continuum} then satisfies
\begin{equation}
 (*_0T)_+-(*_0T)_-=\ell g^2[Q_\Gamma,n|_\Gamma].
 \label{eq:torsionjump}
\end{equation}
This is a jump in torsion across a flux defect. Its lattice flux
counterpart is Eq.~\eqref{eq:flux}. The transverse colour direction
in Eq.~\eqref{eq:torsionjump} uses the chosen Cartan reduction.
For example, on a smooth patch with \(\Phi\ne0\) the prescription
\(n=\Phi/|\Phi|\) makes \([F_A,n]\) vanish pointwise. With this
prescription the transverse current enters
\(e=\ell\mathcal J_\perp/|\Phi|\), where the frame is geometric
when it has rank two.

\section{Lattice torsion observables and exact checks}
\label{sec:latticetorsion}

\subsection{A torsion action and its representation sum}

With normalized sphere measure \(\dd\nu\), define
\begin{align}
 Z(\lambda,\rho)
 &=\int\prod_e\dd U_e\prod_x\dd\nu(n_x)\,
    Z_F[U]\prod_p B_p(U_p)\,
    \exp\!\left[-\lambda\sum_p t_p-\rho\sum_{xy}
                      \bigl(1-n_x\cdot R(U_{xy})n_y\bigr)\right],\\
 t_p&=\frac{1}{4\ell^2}\sum_{x\in p}|\T_{p,x}|^2 .
 \label{eq:ZCartan}
\end{align}
The link sum counts each unoriented edge once. Averaging the squared
translation over the corners avoids a choice of basepoint in the action.
The axis is shared between all incident cells. At \(\lambda=\rho=0\)
the normalized \(n\)-integrals give the original partition function
exactly. In the gauge of Eq.~\eqref{eq:Haargeometry}, with the
link measure denoted by \(\dd\mu(e_l,H_l)\), the same family is
\begin{align}
 Z_{\rm geom}(\lambda,\rho)
  &=\int\prod_l\dd\mu(e_l,H_l)\,
       Z_F[U(e,H)]\prod_p B_p\bigl(U_p(e,H)\bigr)
                 e^{-S_{\rm geom}(e,H)},\nonumber\\
 S_{\rm geom}(e,H)
  &=\lambda\sum_p t_p(e,H)
       +\rho\sum_l \bigl[1-\cos(|e_l|/\ell)\bigr].
 \label{eq:geometricZ}
\end{align}
This integral equals \(Z(\lambda,\rho)\) at every finite coupling.
The rotational holonomy \(H_{p,x}\) is free to fluctuate.

An explicit local tensor prescription is obtained by expanding
\(e^{-\lambda t_p}\) on its four link arguments and four axis arguments,
and the stiffness factor on its one link and two axis arguments.
The stiffness factor has a single-spin resolution. For
\(z=n_x\cdot R(U_{xy})n_y\),
\[
 e^{-\rho(1-z)}=e^{-\rho}\sum_{L\geq0}(2L+1)i_L(\rho)P_L(z),
 \qquad
 i_L(\rho)=\tfrac12\int_{-1}^{1} e^{\rho t}P_L(t)\,\dd t .
\]
The addition theorem inserts an integer-spin matrix \(D^L(U_{xy})\)
and one harmonic at each endpoint. Use
\(\sqrt{2J+1}\,D^J_{mn}(U)\) and spherical harmonics \(Y_{LM}(n)\)
orthonormal for \(\dd\nu\). If \(\mathcal K\) is either factor and
\(\mathcal B_{\alpha}\) a product of these basis functions, the local
tensor is
\[
 \widehat{\mathcal K}_\alpha=
 \int\prod_{e\in\mathcal K}\dd U_e
      \prod_{x\in\mathcal K}\dd\nu(n_x)\,
       \mathcal K\,\overline{\mathcal B_\alpha}.
\]
Multiply these tensor expansions by the original plaquette and hopping
expansions. At each link the enlarged tensor product is Haar-projected
onto \(\Inv_{\SU(2)}\), with conjugate factors when required by orientation.
At each site the harmonics contract with
\(\int\dd\nu\,\prod Y_{L M}\), evaluated by iterative Gaunt couplings,
and the fermionic slots contract with the original Grassmann tensor.
This gives the state sum for \(Z(\lambda,\rho)\) for any number of
staggered flavours. The two new kernels carry only constant modes at
zero deformation, yielding the original \(9j\) network. Finite-coupling
kernels are bounded and are continuous off the antipodal set. The sum
can be defined by heat smoothing each kernel on its compact product
space, taking the representation cutoffs to infinity at positive
smoothing time, and then taking that time to zero by dominated
convergence. No pointwise convergence of an unsmoothed sharp cutoff is
required.

\subsection{Algebraic closure and the \texorpdfstring{\(j\)}{j}-mixing rule}

There is a second discretization with the same smooth leading torsion.
Transport the chords \(\ell(R(U_{xy})n_y-n_x)\) by the full connection
around a plaquette. The sum telescopes to
\[
 \Delta_{p,x}=\ell(R(U_{p,x})n_x-n_x),\qquad
 d_{p,x}=|\Delta_{p,x}|^2/\ell^2
       =2\bigl(1-n_x\cdot R(U_{p,x})n_x\bigr).
\]
The finite-spacing observables \(d_{p,x}\) and
\(|\T_{p,x}|^2/\ell^2\) are distinct. For instance take \(U_e=1\) on
one cell and axes \((\hat z,\hat x,\hat y,\hat z)\) in cyclic order.
At the first corner \(\Delta_{p,x}=0\), while the three right-angle
geodesic legs develop to \((\pi\ell/2)\hat y\). The final leg has
zero length.

At \(\lambda=\rho=0\), integrating the axis at the marked corner gives
\begin{equation}
 \overline d_p=2-\tfrac23\chi_1(U_p).
 \label{eq:average}
\end{equation}
For a one-point insertion this replaces only the marked plaquette
coefficient in the original \(9j\) sum,
\begin{equation}
 w^{[d]}_p(k)=2w_p(k)
   -\frac23\sum_{\substack{j\in\frac12\mathbb Z_{\ge0}\\
            |j-1|\le k\le j+1,\ j+1+k\in\mathbb Z}} w_p(j).
 \label{eq:shift}
\end{equation}
Thus the numerator of \(\langle\overline d_p\rangle\) is the original
tensor sum with \(w_p\) replaced by \(w^{[d]}_p\), with all quark
contractions included. The triangle condition handles \(j=0,\frac12\)
without exceptions to the rule. Products at different marked sites
factorize under the independent-axis average. Several insertions
sharing a site use higher moments of its common axis.

An exactly central deformation is available if each plaquette has its
own independently averaged axis, or if one chooses a single corner per
plaquette with distinct chosen sites and \(\rho=0\). For
\(U=\cos\theta\,1-i\sin\theta\,\hat b\cdot\sigma\), the local factor is
\[
 \int\dd\nu(n)e^{-\lambda d(U,n)}
       =\int_0^1\dd z\,e^{-4\lambda\sin^2\theta(1-z^2)} .
\]
Multiplying \(B_p\) by this function keeps exactly the original \(9j\)
structure. This special deformation averages away the relative
orientation of the local axes. Equation~\eqref{eq:ZCartan} retains that
information through the common site axes and the tangent transport.

\subsection{The fixed-flux continuum limit of the closure insertion}
\label{sec:closurelimit}

A heat-kernel plaquette provides a continuum normalization for
Eq.~\eqref{eq:shift}. Put \(s=g^2 A_p/2\), \(C_j=j(j+1)\), and
\(R_j(s)=w_p^{[d]}(j)/w_p(j)\). The normalized trace over
\(V_j\otimes V_1\) gives
\[
 R_j(s)=2-2\,\frac{\tr_{j\otimes1}
             \exp[-s(2+2\mathbf J\cdot\mathbf S)]}{3d_j}
       =4s-\left(4+\tfrac83 C_j\right)s^2+O(s^3)
\]
at fixed \(j\). Here \(\mathbf J\) and \(\mathbf S\) are the spin-\(j\)
and spin-one generators. The normalized trace of
\(\mathbf J\cdot\mathbf S\) vanishes and its second moment is
\(2C_j/3\). With the indicated vacuum subtraction and sign, this yields
\begin{equation}
 \lim_{A_p\to0}\frac{\ell^2}{A_p^2}\bigl[R_0(s)-R_j(s)\bigr]
       =\tfrac23\ell^2g^4 C_j .
 \label{eq:torsionren}
\end{equation}
This matches the axis-averaged canonical flux square in
\(T=\ell[F_A,n]\), since
\(\int\dd\nu(n)|[\Phi,n]|^2=\tfrac23|\Phi|^2\).
Equation~\eqref{eq:torsionren} is a fixed-channel limit of
the chord insertion. Its leading term before subtraction is
common to all channels and diverges after division by \(A_p^2\).
The matching leaves the independent-axis, finite-spacing
observable of Eq.~\eqref{eq:Cartan} distinct.

For two external fundamental sources on an open spatial
interval, with vacuum flux outside the sources and dynamical
quark loops omitted, Eq.~\eqref{eq:flux} fixes \(j=\tfrac12\)
between the sources. The heat-kernel area law then gives
\(V(L)=3g^2 L/8\) for the separation-dependent energy. The
corresponding value in Eq.~\eqref{eq:torsionren} is
\(\ell^2g^4/2\). These give benchmarks in a single fixed-flux
sector for the energy and the normalized closure insertion.

\subsection{An intrinsic probe on two adjacent plaquettes}

Let \(p,q\) share an edge and base both loops at the same endpoint.
Write \(U_r=a_r1-i\,b_r\cdot\sigma\) with \(a_r^2+|b_r|^2=1\).
Using the unnormalized curvature axis \(b_q\) for the chord defect of
\(p\) defines a polynomial gauge invariant of the original fields,
\begin{equation}
 \Om_{pq}=|(R(U_p)-1)b_q|^2
       =4|b_p\times b_q|^2
       =2-\chi_{1/2}(U_pU_qU_p^{-1}U_q^{-1}) .
 \label{eq:O}
\end{equation}
When \(b_q\ne0\), \(\Om_{pq}/|b_q|^2\) is the squared dimensionless
chord defect along its unit axis. If either loop is central,
\(\Om_{pq}=0\). Moving the base to the other endpoint by the shared
link simultaneously conjugates both loops, preserving the invariant.
For smooth fields of a square mesh, transport \(q\) back to \(p\)
and let \(\nu\) denote their separation direction. With
\(U_p=1-ia^2 f\cdot\sigma/2+O(a^3)\), the leading term is
\[
 \Om_{pq}=\tfrac14 a^{10}|f\times D_\nu f|^2+O(a^{11}) .
\]
The two neighbouring curvature vectors agree at leading order. In the
classical Yang--Mills equation \(D_A(f/g^2)=\mathcal J\), the leading
probe is proportional to \(|f\times\mathcal J_\nu|^2\). Its continuum
scaling differs from that of Eq.~\eqref{eq:continuum} for an independent
smooth \(n\).

The exact insertion into the dual has a scalar part and a single
spin-two contraction. Let \(M(U)=\frac12(R(U)+R(U)^{\mathsf T})
-\frac13\chi_1(U)I\). Then
\begin{equation}
 \Om_{pq}=\frac{(3-\chi_1(U_p))(3-\chi_1(U_q))}{6}
             -M(U_p):M(U_q).
 \label{eq:spin2}
\end{equation}
Indeed \(M(U)=2(b b^{\mathsf T}-|b|^2 I/3)\) and
\(4|b|^2=3-\chi_1(U)\). The scalar part uses the character shift on
each face. For the second term append one adjoint strand around each
face, fuse it into the face \(j\) by the \(j\otimes1\) Clebsch--Gordan
maps, and contract the symmetric traceless spin-two components of
the two based strand matrices into a singlet at the common corner.
This is an insertion into the original quark-coupled dual, with the
site recoupling decorated by a spin-two contraction there.

\subsection{Exact checks on open patches}
\label{sec:checks}

Both directions are open in these checks. Set \(m=0\) and use
equal hopping amplitudes \(h\). On a single plaquette choose tree
gauge leaving its holonomy \(P\).
The massless Dirac matrix in the even/odd basis is
\(D=\left(\begin{smallmatrix}0&K\\-K^\dagger&0\end{smallmatrix}\right)\),
where \(K=\left(\begin{smallmatrix}I&I\\ P^\dagger&-I\end{smallmatrix}\right)\)
has \(2\times2\) colour blocks and
\(\det D=(2+\chi_{1/2}(P))^2\) at \(h=1\). The relative staggered
sign around the square enters the minus block. For one flavour and a
general central plaquette weight, this gives
\begin{align}
 Z_{\square}/h^8 &=5w(0)+4w(\tfrac12)+w(1),\\
 \langle\overline d_p\rangle_{\square}
 &=2-\frac23\,
 \frac{w(0)+4w(\tfrac12)+6w(1)+4w(\tfrac32)+w(2)}
      {5w(0)+4w(\tfrac12)+w(1)}.
 \label{eq:openfinitebeta}
\end{align}
The first equality follows by expanding the determinant in
characters. The second follows either by multiplying it by
Eq.~\eqref{eq:average} or by replacing the face coefficient as in
Eq.~\eqref{eq:shift}. This checks the insertion at finite gauge
coupling on an open plaquette.

For the remaining examples take \(h=1\) and \(\beta=0\).
On a \(2\times1\) strip of two plaquettes,
a tree gauge sets all horizontal links and the left vertical link to
identity, leaving vertical links \(P\) and \(QP\). Now
\[
 K=\begin{pmatrix} I&I&0\\P^\dagger&-I&I\\-I&0&QP\end{pmatrix},
 \qquad
 \det D=\big[3+2(a_p+a_q+a_pa_q-b_p\cdot b_q)\big]^2 .
\]
Eliminating two block pivots leaves the quaternion
\(I+QP+P^\dagger QP\). Its squared norm gives the bracket in the
determinant. The Haar variables \(P,Q\) are independent before
including the determinant.

In both integrals the \(N_f\)-flavour weight is \((\det D)^{N_f}\).
For \(a=\frac12\tr U\) under Haar,
\(\langle a^{2r}\rangle=\frac{1}{4^r(r+1)}\binom{2r}{r}\).
On the strip \(z=\hat b_p\cdot\hat b_q\) is uniform on \([-1,1]\)
independently of \(a_p,a_q\). These moments give the following normalized
values. The two \(Z\) columns are the corresponding Haar integrals of
the fermion weight at the stated normalization.
\begin{center}
\begin{tabular}{@{}crcrc@{}}
\toprule
\(N_f\) & \(Z\), one plaquette & \(\langle\overline d_p\rangle\) &
 \(Z\), strip & \(\langle\Om_{pq}\rangle\)\\
\midrule
0 & 1  & \(2\)     & 1   & \(3/2\)\\
1 & 5  & \(28/15\) & 12  & \(11/8\)\\
2 & 42 & \(11/7\)  & 303 & \(108/101\)\\
\bottomrule
\end{tabular}
\end{center}
Both probes decrease with \(N_f\) on the two patches at these
couplings. For the tangent closure we also evaluated
Eq.~\eqref{eq:Cartan} for a constant axis \(\hat z\) and noncommuting
link generators \(A_1=(1,0.2,0.4)\), \(A_2=(-0.3,1,0.8)\) in the
\(T_a\) basis, with \(\ell=1\). The residual in
\(\T_{p,x}/a^2-[F_{12},n]\) decreases from \(2.28\times10^{-2}\)
to \(2.85\times10^{-3}\) on successive halvings from \(a=0.04\) to
\(a=0.005\), consistent with the leading continuum relation.

\section{Continuum Cartan gravity and compact quantization}
\label{sec:grav}

Consider the first-order gravity action
\begin{align}
 S_\alpha&=\int\left[X\,\dd\omega+X_a D_\omega e^a+
              V(X,Y)e^1\wedge e^2\right],\\
 Y&=\tfrac12(X_1^2+X_2^2),\qquad
 V=X+\alpha(Y+X^2/2),\qquad
 C=e^{\alpha X}(Y+X^2/2).
 \label{eq:gravity}
\end{align}
We use \(T^1=\dd e^1-\omega\wedge e^2\) and
\(T^2=\dd e^2+\omega\wedge e^1\). The area is dynamical in Eq.~\eqref{eq:gravity}, with curvature
radius set to one. Replacing the fixed area in the quadratic
first-order Yang--Mills term by the coframe area defines this
deformation. It is a separate theory from the exact rewriting in
Sec.~\ref{sec:cartan}. The Poisson brackets are
\(\{X,X_1\}=X_2\), \(\{X,X_2\}=-X_1\) and
\(\{X_1,X_2\}=V\). The Casimir condition follows from
\(\partial_X C=V\partial_Y C\). At \(\alpha=0\) the action is the
compact BF form of Euclidean Jackiw--Teitelboim gravity
\cite{CPP}. The general Poisson sigma model quantization is
described in Ref.~\cite{SS}.

On the compact regular component at \(\alpha>0\), take
\(0<C<2e^{-2}/\alpha^2\). Let \(X_-<0<X_+\) be the two roots
nearest zero of \(e^{\alpha X}X^2/2=C\). The leaf is a sphere
with symplectic area \(2\pi(X_+-X_-)\). The quantized compact
states satisfy \(X_+(C_n)-X_-(C_n)=\hbar n\). We keep this branch
only, with the option of adjoining its point at \(C=0\). Define
\[
 R(C)=\tfrac12(X_+-X_-),\qquad b_C=\tfrac12(X_++X_-).
\]
The change of target variables
\begin{equation}
 J_3=X-b_C,\qquad
 J_1+iJ_2=
    \frac{\sqrt{R(C)^2-J_3^2}}{\sqrt{X_1^2+X_2^2}}\,(X_1+iX_2)
 \label{eq:map}
\end{equation}
extends through the two regular poles. It preserves the symplectic
form because it translates \(X\) by a leafwise constant and leaves
the azimuth unchanged. The new brackets are the linear
\(\mathfrak{su}(2)\) brackets. Write \(X^I=(X_1,X_2,X)\) and
\(A_I=(e^1,e^2,\omega)\). In the Poisson sigma action the one-forms
transform as
\begin{equation}
 \widetilde A_i=\frac{\partial X^I}{\partial J_i}A_I .
 \label{eq:covector}
\end{equation}
The gravity action in these variables is BF on the image of the
compact branch, up to the boundary term that relates the two
first-order polarizations.

\subsection{Compact spectrum and a localized torsion source}
\label{sec:gravity-spectrum}

On the regular compact component the two-form of the symplectic
leaf is, up to orientation, \(\dd X\wedge\dd\phi\), where
\(\phi=\arg(X_1+iX_2)\). This follows directly from
\(\{X,\phi\}=-1\). Each integral compact leaf gives one state on
the canonical circle, since the leaf is simply connected
\cite{SS}. In particular the largest allowed regular \(n\) obeys
\[
 \hbar n<\frac{2}{\alpha}\bigl[1+W_0(e^{-1})\bigr],
\]
where \(W_0\) is the principal Lambert function. This is obtained
by letting the negative pole approach \(-2/\alpha\) at the end
of the compact branch. The cap is absent at \(\alpha=0\), when
the area condition labels the usual \(j=n/2\) BF states.
We use the canonical Poisson-sigma Hilbert space restricted to
these leaves. The metric interpretation applies on the
nondegenerate-frame sector.

A marked point \(p\) can carry a gauge-invariant Casimir source
\(uC(X(p),X_a(p))\) in the classical action. With \(\delta_p\) the
delta two-form, variation with respect to \(X_a\) gives
\begin{equation}
 T^a=-\alpha X_a\,e^1\wedge e^2
                 -u e^{\alpha X}X_a\,\delta_p .
 \label{eq:pointsource}
\end{equation}
The source leaves the Casimir constant away from the puncture
and its Euclidean insertion \(e^{-u\widehat C}\) is diagonal
in the leaf label. The Wilson source below instead connects
different labels. These are two separate source couplings.

\section{Quark worldlines and gravitational line operators}
\label{sec:lines}

\subsection{Thermal winding in the staggered action}

Let \(M=S_\tau^1\times I\), with \(\tau\sim\tau+\beta_\tau\) and
\(\beta_\tau=N_t a_\tau\). The fermions are antiperiodic around the
time circle. We use quark chemical potential \(\mu\), so a two-quark
baryon has chemical potential \(2\mu\). A forward or backward
temporal hop carries \(e^{\pm a_\tau\mu}\), respectively, multiplying its
original staggered coefficient and its fundamental colour matrix
\cite{PAT}. For an oriented closed walk \(\gamma\), the difference
between the numbers of forward and backward temporal hops is
\(N_t w_\gamma\), where \(w_\gamma\in\mathbb Z\) is its winding.
The fugacity of a line with net quark number \(q_\gamma\) is
\begin{equation}
 z_\gamma=\exp(\beta_\tau\mu q_\gamma w_\gamma).
 \label{eq:wind}
\end{equation}
For a single fundamental walk one can set \(q_\gamma=1\) and
encode quark versus antiquark by reversing its orientation.
For a fused strand, \(q_\gamma\) is the signed number of
fundamentals it carries. The colour representation and \(q_\gamma\)
are separate labels. A two-quark singlet carries \(q_\gamma=2\).
A quark--antiquark strand can carry adjoint spin and \(q_\gamma=0\).
The antiperiodic sign is part of the original loop coefficient
and is separate from Eq.~\eqref{eq:wind}. This is the same temporal
winding mechanism used in determinant decompositions \cite{DG}.

For example, where the trace-log hopping series converges,
\(\log\det(m+K)\) has a sum of \(\tr K^L\), and each closed walk
in \(\tr K^L\) has precisely the fugacity in Eq.~\eqref{eq:wind}.
The rule also follows without a convergence assumption from the
finite Grassmann expansion. With forward and backward occupations
\(k_l,r_l\) the fugacity of a configuration is
\(\exp[a_\tau\mu\sum_{l\parallel\tau}(k_l-r_l)]\). Grassmann
saturation gives conserved net occupation at every site.
Any oriented cycle decomposition of this current gives the
same product of fugacities. The colour contractions and local
Grassmann weights remain those of the original dual.

For a prescribed simple fundamental path, the colour factor is
\(\chi_{1/2}(\prod_{l\in\gamma}U_l)\). In a smooth limit of a
fixed path it becomes
\begin{equation}
 {\cal W}_{\rm Cartan}(\gamma;\mu)=
 e^{\beta_\tau\mu w_\gamma}\,
 \tr_{1/2}\Hol_\gamma(A),\qquad
 A=e^1T_1+e^2T_2+\omega T_3,\quad T_i=-i\sigma_i/2.
 \label{eq:cartanline}
\end{equation}
Here we use the transverse coefficients of \(A\) as frame
components, absorbing the fixed quarter-turn of
Sec.~\ref{sec:cartan}. The frame has been rescaled to curvature
radius one and the smooth Cartan axis is fixed locally to \(T_3\).
Equation~\eqref{eq:cartanline} specifies the colour factor.
The continuum matter propagation and the sum over paths still
depend on the matter theory. In a gravitational model the fugacity
can be specified by an external flat quark-number connection
\(b=\mu\,\dd\tau\). Its thermal holonomy fixes \(e^{\oint_\gamma b}\)
without any choice of local frame. The period \(\beta_\tau\) is
part of the thermal boundary data.

\subsection{The Cartan and BF connections}

The Cartan connection used in Eq.~\eqref{eq:cartanline} is \(A_I T_I\).
The ordinary flat BF connection of Eq.~\eqref{eq:covector} is
\(\widetilde A_iT_i\). Their first-order difference is explicit.
Expanding the two roots of the leaf gives
\(J_3=X+\alpha(X^2+X_1^2+X_2^2)/2+O(\alpha^2)\) and
\(J_{1,2}=X_{1,2}+O(\alpha^2)\). Hence
\begin{equation}
 A_i=\widetilde A_i+\alpha J_i\widetilde A_3+O(\alpha^2).
 \label{eq:deform}
\end{equation}
The path-ordered expansion of the original quark line therefore
has an insertion of \(\alpha J_iT_i\widetilde A_3\) inside its BF
parallel transport. The complete line, including this term, has
the same fugacity. This supplies a continuum expression for the
line before reducing to the topological Hilbert space.

\subsection{An exact comparison on a smooth gravity cylinder}

The distinction between the two connections can be tested without
a series in \(\alpha\). On a source-free regular patch set
\(X_2=0\), \(X_1=r>0\). An exact nondegenerate geometry is
\begin{align}
 r^2&=2C e^{-\alpha X}-X^2,\qquad
 V=X+\alpha C e^{-\alpha X},\\
 e^1&=e^{\alpha X}r\,\dd\tau,\qquad
 e^2=\frac{\dd X}{r},\qquad
 \omega=e^{\alpha X}V\,\dd\tau .
 \label{eq:geometry}
\end{align}
Indeed \(r\partial_X r=-V\).
The torsion satisfies \(T^a=-\alpha X_a e^1\wedge e^2\) and
\(\dd\omega=-(1+\alpha X)e^1\wedge e^2\), as required by the
multiplier equations. An annular patch strictly between the two
roots avoids a degeneration of the coframe.

Use the level curve \(X=X_0\) as a relational definition of the
thermal line. In the periodic frame of Eq.~\eqref{eq:geometry} the
Cartan loop of winding \(w\) is
\begin{align}
 {\cal W}_{\rm Cartan}(X_0,C;w,\mu)
 &=2e^{\beta_\tau\mu w}
     \cos\!\left(\frac{|w|\beta_\tau}{2}K(X_0,C)\right),\\
 K(X,C)^2&=e^{2\alpha X}(r^2+V^2)
       =2C e^{\alpha X}(1+\alpha X)+\alpha^2 C^2 .
 \label{eq:actualhol}
\end{align}
The BF connection is flat on the same patch. Consequently its
holonomies on these level curves are conjugate, independently of
\(X_0\). More explicitly, in \((C,X,\arg(X_1+iX_2))\) coordinates
the one-form conjugate to \(C\) is
\(A_C=e^1\partial_C r=\dd\tau\) in this gauge, while the component
conjugate to \(X\) is \(\omega+e^1\partial_Xr=0\) at fixed \(C\).
In the linear variables
this is \(A_C=R'(C)\widetilde A_R\), where \(\widetilde A_R\) is the
radial component along \(J\). Thus its fundamental trace at
winding \(w\) is \(2\cos(|w|\beta_\tau/[2R'(C)])\).
At \(\alpha=0\), \(1/R'(C)=K=\sqrt{2C}\), and the two loop factors agree.

At fixed \(C>0\) and \(\alpha>0\),
\(\partial_X K^2=2\alpha C e^{\alpha X}(2+\alpha X)\)
on the compact regular branch. The original Cartan trace in
Eq.~\eqref{eq:actualhol} therefore depends on the relational
location of the loop. A topological BF Wilson line, even
multiplied by a function of \(C\) alone, cannot give this family
of traces for all \(X_0\). This is an explicit obstruction to
identifying the original colour loop with the transported
topological defect at finite \(\alpha\). The thermal fugacity is
independent of this distinction.

There is also an obstruction on the compact reduced phase space.
At fixed coordinate period \(\beta_\tau\), the local solutions allow
a constant common rescaling of the \(\dd\tau\) components of
\(e^1,\omega\). Write \(p_C=\oint A_C\) in this family and
\(\vartheta=p_C/R'(C)\) for the BF holonomy angle, of period \(4\pi\)
in our generator convention. The actual Cartan trace becomes
\[
 2\cos\!\left(\tfrac{w}{2}K(X_0,C)R'(C)\vartheta\right).
\]
For generic \(X_0\) this expression is not periodic in
\(\vartheta\) with period \(4\pi\), since
\(w K(X_0,C)R'(C)\) need not be integral. The trace therefore
requires additional gravitational boundary or line data if it is
to be defined beyond the compact BF holonomy quotient.
The external fugacity stays fixed in this comparison. This argument
uses the compact BF quotient at fixed coordinate period. The
rescaling can change a proper boundary length. A gravitational
boundary condition fixing that length can therefore exclude the
rescaled geometry. The comparison between two relational level
curves on the same cylinder applies without this rescaling.

\subsection{Exact quantum amplitudes for the topological line model}

We now define a quantum source in the gravity model by using the
Wilson operator of \(\widetilde A\). Quantize with the thermal
circle as the canonical circle and evolve transversely along \(I\).
Write \(j=n/2\) and let \(\Pi_\alpha\) project onto the retained
compact labels in the BF character basis. For a function \(f\)
of the circle holonomy let \(M_f\) denote multiplication by \(f\).
A simple source with colour spin \(r\) and quark number \(q\)
then has exact matrix elements
\begin{equation}
 \bigl(\Pi_\alpha M_{\chi_r}\Pi_\alpha\bigr)_{kj}\,
                e^{\beta_\tau\mu q w}
   =N_{jr}^{\,k}\,e^{\beta_\tau\mu q w},
   \qquad j,k\text{ retained},\qquad |w|=1 .
 \label{eq:fusion}
\end{equation}
Here \(N_{jr}^{\,k}\) is the Clebsch--Gordan multiplicity.
The trace is real for \(\SU(2)\), while the two orientations
have opposite fugacities. A single path making \(|w|>1\) circuits
has character \(\chi_{1/2}(U^w)\), with the exact identity
\[
 \chi_{1/2}(U^w)
 =\chi_{|w|/2}(U)-\chi_{|w|/2-1}(U).
\]
Thus it carries a difference of two fusion matrices and the same
winding fugacity from Eq.~\eqref{eq:wind}. A contractible loop in
this topological model has trivial holonomy in a source-free
region. For disjoint thermal lines the amplitude is the ordered
product of their projected matrices. A separate Euclidean
Casimir insertion \(e^{-u\hat C}\) in a region supplies the
diagonal matrix element \(e^{-u C_n}\).

The static staggered determinant gives a check and a source
matrix including both orientations. Suppress spatial hopping and
take even \(N_t\), temporal hopping coefficient \(h_t>0\), mass
\(m\) and \(\widehat\mu=a_\tau\mu\). In a fixed temporal holonomy
\(U\in\SU(2)\) define
\[
 E=\operatorname{arsinh}(m/(2h_t)),\qquad
 z_\pm=e^{-N_t E\pm\beta_\tau\mu}.
\]
After division by the holonomy-independent factor
\(h_t^{2N_t}e^{2N_t E}\), the exact determinant is
\begin{equation}
 {\cal D}(U;\mu)=
 \bigl[1+z_+\chi_{1/2}(U)+z_+^2\bigr]\,
 \bigl[1+z_-\chi_{1/2}(U)+z_-^2\bigr].
 \label{eq:det}
\end{equation}
To derive this, let \(u\) be a holonomy eigenvalue. The eigenvalues
of the antiperiodic temporal shift obey \(\xi^{N_t}=-u\).
The determinant in that colour channel is the product of
\(m+h_t(e^{\widehat\mu}\xi-e^{-\widehat\mu}\xi^{-1})\).
Factoring the quadratic in \(e^{\widehat\mu}\xi\) with roots
\(e^{-E}\) and \(-e^E\) gives
\(h_t^{N_t}e^{N_t E}(1+z_+u)(1+z_-u^{-1})\).
The two colour eigenvalues give Eq.~\eqref{eq:det}.
This is the one-dimensional staggered determinant at a fixed
holonomy \cite{RV}. In the continuous-time limit
\(h_t=1/(2a_\tau)\), \(N_tE\to\beta_\tau m\).
In particular the baryon singlets carry \(e^{\pm2\beta_\tau\mu}\).

For the topological source model the corresponding operator is
\(\Pi_\alpha M_{\cal D}\Pi_\alpha\). Using
\(\chi_{1/2}^2=1+\chi_1\), its exact coefficients are
\begin{align}
 (\Pi_\alpha M_{\cal D}\Pi_\alpha)_{kj}
     &=c_0\,\delta_{kj}+c_{1/2}N_{j,1/2}^{\,k}
                            +c_1 N_{j,1}^{\,k},\label{eq:matrix}\\
 c_0&=(1+z_+^2)(1+z_-^2)+z_+z_-,\nonumber\\
 c_{1/2}&=z_+(1+z_-^2)+z_-(1+z_+^2),\qquad
 c_1=z_+z_- .\nonumber
\end{align}
The projection is applied to the whole determinant at a single
insertion. Projecting each factor in Eq.~\eqref{eq:det} separately
would insert an extra intermediate projection and can change the
result at the end of the compact spectrum.

\subsection{Two static flavours and the transfer spectrum}
\label{sec:staticphase}

For two degenerate flavours the temporal source at one site is
\({\cal D}(U;\mu)^2\) at the same holonomy \(U\).
Its spin coefficients \(w^{(2)}_r\), in increasing order
\(r=0,\tfrac12,1,\tfrac32,2\), follow from Eq.~\eqref{eq:matrix}
and the character product:
\begin{equation}
 (w^{(2)}_0,w^{(2)}_{1/2},w^{(2)}_1,w^{(2)}_{3/2},w^{(2)}_2)=
 (c_0^2+c_{1/2}^2+c_1^2,\
  2c_{1/2}(c_0+c_1),\
  2c_0c_1+c_{1/2}^2+c_1^2,\
  2c_{1/2}c_1,\ c_1^2).
 \label{eq:twoflavourstatic}
\end{equation}
We take an array of identical temporal source lines and define
the spatial transfer matrix
\(T_\alpha=\Pi_\alpha M_{{\cal D}^2}\Pi_\alpha\).
For \(N_x\) lines the partition function is a boundary matrix
element of \(T_\alpha^{N_x}\).
At finite \(\beta_\tau\) and real \(\mu\) the matrix has a
positive diagonal and positive nearest-spin entries. On the
consecutive compact labels it is primitive. Consequently
\(f=-\beta_\tau^{-1}\log\lambda_{\max}\) is analytic at fixed
compact cutoff. The eigenvalue ratios determine spatial
correlation lengths for operators with the corresponding
overlap. The transfer is along space, so these eigenvalues
have a different spectral meaning from the baryon energies
in Sec.~\ref{sec:mobile}.

For example, retain \(j=0,\tfrac12\) and take the low-temperature
onset scaling with \(m>0\) and
\(z=\exp[\beta_\tau(\mu-m)]\) fixed. The backward fugacity
tends to zero, and the symbol is
\((1+z\chi_{1/2}+z^2)^2\). At \(z=1\) its projection gives
\begin{equation}
 T_\alpha=\begin{pmatrix}5&4\\4&6\end{pmatrix},
 \qquad
 \lambda_\pm=\frac{11\pm\sqrt{65}}2 .
 \label{eq:staticexample}
\end{equation}
In the strict zero-temperature limit with no spatial fermion
hopping, the quark density per site changes from \(0\) to \(4\)
at \(\mu=m\) for degenerate flavours and positive \(\mu\).
For two distinct positive masses it changes by \(2\) at
each mass. This follows from the leading colour-singlet
monomial of each factor when its forward fugacity diverges.

The heat-kernel regularization of static QCD on a spatial
cylinder uses the full spin tower and has the transverse
transfer matrix \(G^{1/2}M_{{\cal D}^2}G^{1/2}\) with
\(G_j=\exp[-g^2\beta_\tau a_x C_j/2]\) for spatial step
\(a_x\). The same static threshold follows from the leading
singlet monomial and the zero-flux vacuum. In the onset
scaling at fixed \(g,a_x>0\), \(G\) projects onto \(j=0\)
as \(\beta_\tau\to\infty\), and the surviving source coefficient
is \(1+3z^2+z^4\). Thus the static threshold agrees while the
two transfer spectra and the finite-temperature rounding
are sensitive to the electric weight.

\section{Mobile baryons at fourth order in spatial hopping}
\label{sec:mobile}

The transfer matrix in Sec.~\ref{sec:staticphase} propagates an array
of temporal source lines in the spatial direction. Its eigenvalues
give static screening lengths. Suppressing spatial quark hopping
removes the processes that transport a baryon between spatial sites,
so this spectrum cannot determine a mobile baryon band or the
binding energy of two mobile baryons. Moreover, the cylinder
comparison in Sec.~\ref{sec:lines} shows that the original colour
line contains information beyond its projected BF counterpart.

We therefore compute these energies from the fixed-background gauge
Hamiltonian with spatial hopping restored. The electric Casimir and
the quark-number fugacity provide common data for the comparison,
while the hopping expansion retains the intermediate colour states
needed for baryon motion. This calculation gives an independent
gauge-theory benchmark for a future gravitational matter coupling.
It also sharpens the static onset estimate: a bound pair can become
competitive with the vacuum before a single mobile baryon does.
The two species below are defined by the Hamiltonian staggered
regularization in one spatial dimension. Matching them to the
continuum taste content of the Euclidean dual requires an additional
analysis of the fermionic transfer matrix; no such matching is
assumed in this benchmark.

\subsection{Hamiltonian and electric sectors}

Take an open spatial chain of lattice spacing \(a\), with zero
external electric flux, and extract the translation-invariant bulk
terms. The excitation energies below refer to this bulk Hamiltonian.
There are two
colours and two staggered species \(f=u,d\). Let \(m>0\), let
\(t\) multiply the spatial hopping operator, and define the
fundamental electric gap \(\Delta=3ag^2/8>0\). The hopping can be
made real by a site-dependent phase convention. In axial gauge the
Hamiltonian in the global colour-singlet subspace is
\begin{align}
 H-\mu\qb
 &=\frac{ag^2}{2}\sum_{x\ {\rm links}}\mathbf J_x^2
   +m\sum_x(-1)^x n_x+t\vb-\mu\qb,\qquad
 \mathbf J_x=\sum_{y\le x}\mathbf Q_y,\label{eq:H}\\
 \vb&=\sum_{x,c,f}
       \bigl(\chi^\dagger_{x,c,f}\chi_{x+1,c,f}
                         +\chi^\dagger_{x+1,c,f}\chi_{x,c,f}\bigr),\\
 \mathbf Q_x&=\tfrac12\sum_f\chi^\dagger_{x,f}
                              \boldsymbol{\sigma}\chi_{x,f}.
\end{align}
The \(\mathbf J_x\) are determined by Gauss's law on an open chain.
A link of colour spin \(j\) costs \(ag^2j(j+1)/2\).
This is the same electric Casimir that enters the two-dimensional
Yang--Mills heat kernel \cite{IM}. For Hamiltonian work at
finite density in the single-species two-colour theory see
Ref.~\cite{FH}. Here \(\qb\) is total quark number relative to the
staggered vacuum, and \(B=\qb/2\). The calculation uses the fixed
background Hamiltonian in Eq.~\eqref{eq:H} and no truncation
of its electric Hilbert space. It is a strong-coupling and
heavy-staggered-mass expansion with
\(|t|\ll \min(m,\Delta)\) as a sufficient control condition.

At \(t=0\) the vacuum has empty even sites \(E\) and full odd
sites \(O\). In the sector with positive baryon number the lowest
manifold at fixed \(B\) has the odd sites full and the even sites
in local colour singlets with occupations \(n_x=0,2,4\).
An occupation-two singlet transforms as a triplet of flavour
\(\SU(2)\). Occupation four is a flavour singlet. A single hop
from this manifold leaves one hole on an odd site, adds one
quark to an even site and opens a \(j=\tfrac12\) electric link.
Its excitation energy is
\[
 D=2m+\Delta.
\]
A baryon moves between even sites through four single hops.
All excitation energies below are measured relative to the
interacting vacuum at the same volume.

\subsection{Linked fourth-order calculation}

Let \(P\) project onto the lowest manifold at fixed \(B\) on a
cluster and \(Q=1-P\). Let \(H_0\) be Eq.~\eqref{eq:H} at \(t=0\)
with the chemical term omitted, and \(E_0\) the unperturbed
cluster energy in the chosen sector. Define
\(K=P\vb^2P\) and \(W=Q\vb^2P\). All one-hop intermediate
states have the common energy denominator \(D\). To fourth order
the block Hamiltonian is
\begin{equation}
 H_{\rm eff}=E_0-\frac{t^2}{D}K+
  t^4\left[
       \frac{K^2}{D^3}
       -\frac{1}{D^2} W^\dagger
                (H_0-E_0)^{-1}_{Q} W
      \right]+O(t^6).
 \label{eq:Heff}
\end{equation}
The folded term \(K^2/D^3\) follows from the energy dependence
of the one-hop resolvent. Odd orders vanish because each hop
changes the parity of the total even-sublattice occupation.
Connected fourth-order contributions use at most two adjacent
links. On disjoint bonds the two orders of making each pair of
one-hop excitations cancel the cross term in the fold, since
their simultaneous energy is \(2D\). To assemble the bulk
result we sum \(EOE\) and \(OEO\) clusters and subtract a
single-bond \(EO\) contribution per spatial link. At second order
each bond contributes \(-t^2(4-n_E)/D\). Relative to the vacuum
this is an increase of \(4t^2/D\) per baryon in the bulk.

For reproducibility, Table~\ref{tab:clusters} gives the
matrix elements used at fourth order. Each \(M_\delta\)
is \(W^\dagger \Pi_\delta W\), with \(\Pi_\delta\) the
projector onto intermediate excitation energy \(\delta\).
Labels are even-site occupations. For \((2,2)\), \(F\) is the
total flavour spin. For the last two rows the entries are
off-diagonal, with the on-site flavour-singlet state phased
so that its coupling to the two-site flavour singlet is negative
in \(H_{\rm eff}\).

\begin{table}[ht]
\centering
\small
\begin{tabular}{@{}llrrrrr@{}}
\toprule
Cluster & Matrix element & \(K\) & \(M_{2\Delta}\)
 & \(M_{4m}\) & \(M_{4m+2\Delta}\) & \(M_{4m+8\Delta/3}\)\\
\midrule
\(EO\)  & \(0\) & \(4\) & \(0\) & \(12\) & \(0\) & \(12\)\\
        & \(2\) & \(2\) & \(0\) & \(4\)  & \(0\) & \(0\)\\
        & \(4\) & \(0\) & \(0\) & \(0\)  & \(0\) & \(0\)\\
\(OEO\) & \(0\) & \(8\) & \(0\) & \(24\) & \(48\)& \(24\)\\
        & \(2\) & \(4\) & \(0\) & \(8\)  & \(8\) & \(0\)\\
        & \(4\) & \(0\) & \(0\) & \(0\)  & \(0\) & \(0\)\\
\(EOE\) & \((0,0)\) & \(8\) & \(0\) & \(24\) & \(48\) & \(24\)\\
        & \((2,0)\) & \(6\) & \(2\) & \(16\) & \(24\) & \(12\)\\
        & \((4,0)\) & \(4\) & \(4\) & \(12\) & \(0\) & \(12\)\\
        & \((2,2),\ F=0\) & \(4\) & \(6\) & \(8\) & \(20\) & \(0\)\\
        & \((2,2),\ F=1\) & \(4\) & \(4\) & \(8\) & \(16\) & \(0\)\\
        & \((2,2),\ F=2\) & \(4\) & \(0\) & \(8\) & \(8\) & \(0\)\\
        & \((2,0)\leftrightarrow(0,2)\)
                      & \(0\) & \(2\) & \(4\) & \(0\) & \(0\)\\
        & \((2,2)_{F=0}\leftrightarrow(4,0),(0,4)\)
                      & \(0\) & \(2\sqrt3\) & \(4\sqrt3\) & \(0\) & \(0\)\\
\bottomrule
\end{tabular}
\caption{Exact two-hop projector weights for the one- and two-baryon
calculation. Reflected entries are equal.}
\label{tab:clusters}
\end{table}

The weights can be evaluated in the Fock basis ordered by
site, flavour and colour. A local triplet basis is
\[
 \chi^\dagger_{u,1}\chi^\dagger_{u,2}|0\rangle,\qquad
 \frac{\chi^\dagger_{u,1}\chi^\dagger_{d,2}
       -\chi^\dagger_{u,2}\chi^\dagger_{d,1}}{\sqrt2}|0\rangle,\qquad
 \chi^\dagger_{d,1}\chi^\dagger_{d,2}|0\rangle.
\]
Apply \(\vb^2\), subtract \(PK\) on the low-state columns and
split the result by the change in even-sublattice occupation.
The electric operator \(3H_E/\Delta=4\sum_x\mathbf J_x^2\)
then has eigenvalues \(0,6,8\) on the resulting two-hop vectors.
Its three spectral projectors are the Lagrange polynomials in this
integer-matrix operator. The eigenvalue \(6\) corresponds to
two fundamental links, and \(8\) to one adjoint link.
Projecting the occupation-two pairs onto total \(F\) gives the
three diagonal \(EOE\) entries in the table. All the weights
were also checked with exact integer Fock vectors, keeping
their norms explicitly. Direct diagonalization of the three-site
cluster at \(m=\Delta=1\) and \(t=0.024\) reproduces the low
eigenvalues in the \(B=0,1,2\) blocks with maximum absolute
errors \(8.8\times10^{-13}\), \(1.35\times10^{-11}\) and
\(2.67\times10^{-11}\), respectively.

\subsection{Single-baryon band}

Let \(M_0\) denote the centre of the one-baryon band. Summing
the connected terms gives
\begin{align}
 M_0&=2m+\frac{4t^2}{D}+t^4 A+O(t^6),\\
 A&=-\frac{36}{D^3}
       +\frac{1}{D^2}\left(
            \frac4m+\frac{18}{3m+2\Delta}-\frac2\Delta\right),\\
 J&=\frac{t^4}{D^2}
          \left(\frac1\Delta+\frac1m\right).
 \label{eq:dispcoeff}
\end{align}
The off-diagonal element between neighbouring even sites is
\(-J\). The \(1/\Delta\) term comes from the intermediate
state with one quark on each end and two electric links.
The \(1/m\) term comes from the intermediate transfer of a
colour singlet across one link. Thus
\begin{equation}
 E_B(k)=M_0-2J\cos(2ak)+O(t^6),\qquad
 M_B=M_0-2J+O(t^6).
 \label{eq:disp}
\end{equation}
The band is a flavour triplet and \(k\) is in the reduced
Brillouin zone. A common quark chemical potential shifts the
whole band by \(-2\mu\).

\subsection{Two-baryon problem}

Measure energies in this section from \(2M_0\). The interaction
between baryons on adjacent even sites and the energy of the
on-site pair are
\begin{align}
 V_0&=-\frac{t^4(3\Delta+2m)}{\Delta D^3},&
 V_1&=0,&V_2&=-2V_0,\\
 U&=-\frac{4t^4\Delta^2}{mD^3(2\Delta+3m)} .
 \label{eq:potentials}
\end{align}
For example, \(V_F\) is the \(EOE\) two-site diagonal at flavour
\(F\) minus twice its one-baryon diagonal plus its vacuum
diagonal. The on-site difference \(U\) follows by comparing
the bulk occupation-four shift with twice the occupation-two
shift. An adjacent pair in \(F=0\) couples to either on-site
pair with matrix element \(-\sqrt3 J\), as is seen from the
last row of Table~\ref{tab:clusters}. The other flavour channels
have no on-site pair.

For total physical momentum \(K_{\rm cm}\) let
\(h=2J\cos(aK_{\rm cm})\), and use the relative coordinate
\(r=1,2,\ldots\) on the even sublattice. In the reduced zone
\(h\geq0\). The bulk relative hopping is \(-h\), and the
\(r=0\) to \(r=1\) matrix element in \(F=0\) is \(-\sqrt3 h\).
For a state below the two-particle continuum write
\(\psi_r\propto z^{r-1}\), \(0<z<1\), and
\(\varepsilon=-h(z+z^{-1})\). The two boundary equations give
\begin{equation}
  (\varepsilon-U)(-h/z-V_0)=3h^2 .
 \label{eq:pair}
\end{equation}
The minimum is at \(K_{\rm cm}=0\), where the magnitudes of
all nonpositive off-diagonal matrix elements are largest.
Introduce \(u=-U/J\) and \(v=-V_0/J\). They obey \(0<u<2\)
and \(0<v<1\) for \(m,\Delta>0\).
At zero total momentum Eq.~\eqref{eq:pair} becomes
\begin{equation}
 \bigl[2(z+z^{-1})-u\bigr](2/z-v)=12.
 \label{eq:root}
\end{equation}
The left-hand side decreases strictly from infinity to
\((4-u)(2-v)<8\) as \(z\) increases to one. Hence there is one
root in \((0,1)\) and the binding energy is
\begin{equation}
 E_{\rm bind}=2M_B-E_{B=2}
    =J\bigl[2(z+z^{-1})-4\bigr]+O(t^6)>0
 \label{eq:bind}
\end{equation}
for sufficiently small nonzero \(t\). The \(F=1,2\) channels
have no state below the continuum at this order, since their
relative Hamiltonian has no on-site pair and a nonnegative
edge potential.

For instance, in units \(m=\Delta=1\) one has
\(J=2t^4/9\), \(M_B=2+4t^2/3-52t^4/45+O(t^6)\),
\(z=0.57208731\), and \(E_{\rm bind}=0.14225433\,t^4+O(t^6)\).

\subsection{Eliminating the on-site pair}
\label{sec:feshbach}

The flavour-singlet relative wave function obeys
\[
 (\varepsilon-U)\psi_0=-\sqrt3 h\,\psi_1,\qquad
 \varepsilon\psi_1=V_0\psi_1-h\psi_2-\sqrt3 h\,\psi_0 .
\]
Eliminating \(\psi_0\) gives an exact Feshbach reduction of the
fourth-order relative Hamiltonian \cite{Feshbach},
\begin{equation}
 V_{\rm eff}(\varepsilon)=
           V_0+\frac{3h^2}{\varepsilon-U}.
 \label{eq:feshbach}
\end{equation}
On the bound level \(\varepsilon<U\), the second term adds
attraction. The coupling is substantial even in the
formal check \(U=V_0=0\) with \(J\) fixed. At zero total
momentum Eq.~\eqref{eq:pair} then gives \(z=1/\sqrt2\)
and \(E_{\rm bind}=(3\sqrt2-4)J\). This check isolates
the effect of the off-diagonal matrix element.

The analogy with the Bogoliubov construction is the spectral
effect of mixing configurations \cite{Bogoliubov}. The
Bogoliubov transformation of a superconducting mean-field
Hamiltonian mixes particle and hole operators. Here the
configurations are two spatial arrangements in the same
\(B=2\) sector. The chemical-potential term shifts each
by \(-4\mu\) and cancels out of the binding energy.
This is a two-body calculation in the dilute limit. A
collective phase of the bound pairs would require their
many-body dynamics.

\subsection{Finite-density implication}

A one-baryon excitation becomes competitive with the vacuum at
\(\mu_1=M_B/2\). The two-baryon state is competitive at
\begin{equation}
 \mu_2=\frac{E_{B=2}}4
       =\frac{M_B}{2}-\frac{E_{\rm bind}}4,
 \qquad \mu_{\rm onset}\leq \mu_2<\mu_1
 \label{eq:onset}
\end{equation}
in the controlled expansion. Spatially separated colour-singlet
pairs give the corresponding dilute trial states. This is an upper
bound on the true onset, which minimizes energy per quark over all
charge sectors.

For comparison the fully saturated state has zero hopping
matrix elements. Its excitation energy per baryon is
\(M_0+Js+O(t^6)\), where the vacuum subtraction gives
\[
 s=-\frac{2(\Delta^2-7\Delta m-6m^2)}
                {(2m+\Delta)(2\Delta+3m)}>-1.
\]
The bound pair has energy per baryon below \(M_0-2J\).
Thus a crossing directly with the fully saturated state also
occurs later than the two-baryon crossing at this order.
Determining the actual onset requires the remaining
multibaryon sectors. The dispersion and binding here are
results at finite spatial lattice spacing in the specified
hopping expansion.

\section{Scope of the correspondence and outlook}

The exact lattice change of variables preserves the
background gauge action and the staggered measure.
Its closure observables and the compact continuum gravity
deformation use related Cartan variables. The continuum
gravity action also replaces the background area by a
coframe area. The exact cylinder comparison shows which
line data are lost when the full Cartan connection is
reduced to compact BF holonomy.

The common temporal fugacity follows from the microscopic
hopping action and holds for general oriented loops.
The projected Wilson matrices give exact topological
source amplitudes for the retained gravity states.
The spatial transfer spectrum of static sources gives
screening lengths and a reference onset. The temporal
spectrum of mobile baryons was obtained separately
from the fixed-background Hamiltonian. Its bound
flavour singlet shifts the upper bound on the onset,
while the lowest energy per quark among larger sectors
remains to be determined.

The massless continuum theory also gives a spectral test for a
more complete correspondence. For two continuum Dirac flavours
the colour-singlet infrared current algebra is
\(\mathrm{USp}(4)_1\), with \(c=5/2\) \cite{DGY}.
This flavour count refers to the two-species Hamiltonian benchmark.
Two unrooted Euclidean staggered fields instead have four Dirac
tastes in their usual continuum limit \cite{HH}; the infrared test
for that theory must use the corresponding four-flavour current
algebra. Establishing a common continuum matter content is thus a
separate requirement for the proposed correspondence.
For the theory with two continuum Dirac flavours, in the
thermodynamic chiral limit the common chemical potential shifts
the quark-number boson, whose current level is \(N_cN_f=4\)
\cite{Kojo}. Completing the square in its
canonical gradient term gives
\(p(\mu)-p(0)=2\mu^2/\pi\) at zero temperature.
Local colour-only correlators are independent of this
chemical potential in that limit. If the continuum operator
matched by Eq.~\eqref{eq:torsionren} is identified with the
renormalized colour flux square in the theory with dynamical
matter, its connected local correlator must pass the same
test. A finite-spacing fixed-channel match alone does not
prove that operator identification.

The colour recoupling, the geometry of individual loops
and the two-baryon binding calculation therefore provide
separate quantitative checks for a possible description with
dynamical geometry and matter.

\appendix
\section{The character dual at general colour rank}
\label{app:pieri}

For one staggered flavour, Eqs.~\eqref{eq:SF} and \eqref{eq:wedge}
hold for \(U_l\in\SU(N)\), with \(A_k=\wedge^k\mathbb C^N\) and
\(0\leq k\leq N\). Expand \(B_p=\sum_R w_p(R)\chi_R\). At an
oriented link the two face labels are \(R,S\), and the relevant
invariant space is
\[
 \Inv_{\SU(N)}\big[(V_R\otimes A_k)\otimes
                              (V_S\otimes A_r)^*\big].
\]
Let \(\mathcal P_k(R)\) denote the set of irreducible representations
obtained by adding a vertical \(k\)-strip to a Young diagram for \(R\),
with at most \(N\) rows, and removing full \(N\)-columns.
Pieri's rule decomposes \(V_R\otimes A_k\) into this set, with
multiplicity one. The unreduced diagrams all have the same number
of boxes, so removal of full columns identifies no distinct diagrams.
For \(T\in\mathcal P_k(R)\cap\mathcal P_r(S)\), the isometries
\(C^T_{R,k}:V_T\hookrightarrow V_R\otimes A_k\) give the invariant
\[
 I_T=\frac1{\sqrt{d_T}}\sum_{u=1}^{d_T}
       C^T_{R,k}|u\rangle\otimes\overline{C^T_{S,r}|u\rangle}.
\]
Schur orthogonality gives the projector \(\sum_T I_T I_T^\dagger\)
with rank bounded by \(\min\{\binom Nk,\binom Nr\}\), independently
of the face labels. The bound is attained for \(k=r\), \(R=S\)
and strictly decreasing row lengths. A missing face has the
trivial representation.

The site tensor and graded contraction of Eqs.~\eqref{eq:sitefermion}--\eqref{eq:dualZ}
extend by replacing the monomer subset \(\{1,2\}\) by \(\{1,\dots,N\}\),
the first term in \(E_x\) by \(\binom N2\), and the two Levi--Civita
symbols by the \(N\)-index symbols. Recoupling pairs
\(A_k\otimes A_r^*\) and \(V_R\otimes V_S^*\). Resolving the identity
in the four-matter-leg singlet space at each site pairs the invariant
gauge and Grassmann tensors. This gives the \(9j\) overlap at \(N=2\)
and keeps the multiplicity labels of the corresponding overlap at
higher rank. For instance, at \(N=3\), \(k=r=1\) and \(R=S=(p,q)\),
the projector has one singlet and
\(\mathbf 1_{p>0}+\mathbf 1_{q>0}\) octet channels, as follows
by counting addable rows. With multiple flavours the forward and
reverse factors are ordered products of their respective exterior
powers. The projector uses iterated Pieri paths with a common final
irrep and independent path labels. After a stable graded permutation
the site integral factorizes by flavour.

The centre selection rule on a link is
\(t(R)-t(S)+\sum_f(k_f-r_f)=0\pmod N\), where \(t(R)\) is
the \(N\)-ality. Summing across a temporal cut cancels the face
charges, including for open space with trivial exterior faces.
For a common chemical potential this gives the fugacity
\(\exp(\beta_T\mu NB)\) for integer baryon winding \(B\) and
temporal circumference \(\beta_T=N_t a_\tau\).

At the Wilson strong-coupling point \(\beta_p=0\),
the one-flavour projector leaves balanced occupations or the
two oriented saturated baryon hops. On a single link at equal
endpoint mass the determinant is \((m^2-a_l b_l)^N\); the
projector of rank one in each balanced sector reproduces the
binomial coefficients. On a single open plaquette with equal
hopping magnitudes \(h\) and \(m=\mu=0\), the determinant is
\(h^{4N}|\det(\mathbf1+U_p)|^2\). For the two lowest ranks its
character polynomial is
\begin{align*}
 \SU(2)\colon\quad &5+4\chi_{1/2}+\chi_1,\\
 \SU(3)\colon\quad &6+5(\chi_{\mathbf3}+\chi_{\overline{\mathbf3}})
       +\chi_{\mathbf6}+\chi_{\overline{\mathbf6}}+2\chi_{\mathbf8}.
\end{align*}
Direct contractions using one-link projectors constructed from the
null space of the Lie-algebra generators reproduce these
coefficients. At \(\beta_p=0\), orthogonality gives \(Z_\square/h^{4N}=N+3\).

\section{Signs at fixed total hopping occupations}
\label{sec:signs}

Throughout this section \(m=\mu=0\) and \(F=N_f\) is the number
of unrooted staggered flavours. We use unit hopping magnitudes,
\(\eta_t=1\) and \(\eta_x=(-1)^t\), with an antiperiodic
fermion seam when time is periodic.
On a bipartite lattice the determinant factor is
\((\det K)^F(\overline{\det K})^F\), with \(K\) the even-to-odd
hopping block. Assign independent formal hopping variables to the two
blocks. Let \(f_{\alpha}(U)\) be the coefficient of a prescribed total
occupation \(\alpha\) in \((\det K)^F\). This coefficient already sums
all assignments to the labelled flavours. For a fixed plaquette label
assignment, the channel-summed coefficient is
\begin{equation}
 {\cal W}_{\alpha\gamma}(\{R_p\})=
 \int [dU]\,f_\alpha(U)\overline{f_\gamma(U)}
                    \prod_p\chi_{R_p}(U_p).
\label{eq:signcoeff}
\end{equation}
The full representation sum \(\widetilde{\cal W}_{\alpha\gamma}\)
has \(B_p\) in place of the characters in
Eq.~\eqref{eq:signcoeff}. It is a Gram matrix in the two
occupation labels. The signs studied below are signs of
its individual entries and of the coefficients before the full sum.

\subsection{An arbitrary-length open ladder}
\label{sec:ladder}

On a \(2\times L\) ladder open in both directions, for all \(N\)
and \(F\), every coefficient in Eq.~\eqref{eq:signcoeff} is
nonnegative. This holds at fixed plaquette representations.
The single-rung case follows from the two-site determinant, so
we take \(L\geq2\).

To prove the claim, first fix the temporal links to the identity.
Index the rows of \(K\) by the even site of each time slice and
its columns by the odd site of that slice. The diagonal colour
matrices are \(S_i=R_i^{(-1)^i}\), where \(R_i\) is the spatial
rung matrix. With \(\eta_x=(-1)^t\), the diagonal hopping sign is
positive. The upper and lower off-diagonal blocks are \(v_i\mathbf1\)
and \(-z_i\mathbf1\), with formal variables \(v_i,z_i\).
Put \(L_0=\mathbf1\), \(L_{i+1}=L_i S_i\), and multiply block
row \(i\) by \(L_i\) and block column \(i\) by \(L_{i+1}^{-1}\).
These unit-determinant transformations put \(K\) in the form
\begin{equation}
 K_{ii}=u_i\mathbf1,\qquad K_{i,i+1}=v_i Q_i,\qquad
 K_{i+1,i}=-z_i\mathbf1,\qquad Q_i=L_i L_{i+2}^{-1}.
\label{eq:ladderK}
\end{equation}
Each \(Q_i\) is a conjugate of the plaquette matrix or its inverse.
The transformation from \((R_0,\ldots,R_{L-1})\) to
\((R_0,Q_0,\ldots,Q_{L-2})\) is triangular with Haar-preserving
steps. Hence the \(Q_i\) are independent Haar variables.
Inverting a plaquette changes its character to that of the dual
representation.

Use \(E=\mathbb C^N\otimes\mathbb C^F\), \(M=NF\), and replace
\(Q_i\) in Eq.~\eqref{eq:ladderK} by \(\widehat Q_i=Q_i\otimes\mathbf1_F\)
to represent \((\det K)^F\) as one determinant. Counting the
occupied rows and columns on either side of a bond forces equal
upper and lower powers \(p_i\). The diagonal power at slice \(i\)
is \(s_i=M-p_{i-1}-p_i\), with \(p_{-1}=p_{L-1}=0\).
Put \(E_i=\wedge^{p_i}E\). After factoring out the formal
hopping monomial, its coefficient is
\begin{equation}
 f_{\boldsymbol p}(Q)=
 \tr\left[
 H_{0,1}H_{1,2}\cdots H_{L-3,L-2}
       \left(\bigotimes_{i=0}^{L-2}\wedge^{p_i}\widehat Q_i\right)^{\!T}
 \right].
\label{eq:laddercoef}
\end{equation}
The endpoint factors are identities. Here \(H_{i-1,i}\) is a real
positive semidefinite operator on \(E_{i-1}\otimes E_i\).
In the increasing exterior bases its elements are
\begin{equation}
 (H_{i-1,i})_{AB,CD}
  =\sum_{|S|=s_i}\epsilon_{SAB}\epsilon_{SCD},
\label{eq:ladderH}
\end{equation}
so it is a Gram operator. It commutes with the simultaneous
colour action on the two bonds.

For the signs in Eq.~\eqref{eq:laddercoef}, expand a bond as
in Eq.~\eqref{eq:wedge}. The two exterior-power signs, the
half-link split and the explicit backward minus in
Eq.~\eqref{eq:ladderK} give a net plus. Each half-link has even
degree. In slice \(i\), the sign in Eq.~\eqref{eq:sitefermion} reduces
modulo two to \(\binom{p_{i-1}}2+\binom{p_i}2\). Each bond term
occurs twice in the product over slices, leaving
Eq.~\eqref{eq:ladderH}. The identity lower matrix identifies
the corresponding colour lists between adjacent slices and
gives the ordered product in Eq.~\eqref{eq:laddercoef}.

Combine Eq.~\eqref{eq:laddercoef} with its conjugate for an
independent occupation \(\boldsymbol q\).
Each bond now carries
\(\rho_i=\wedge^{p_i}\widehat Q_i\otimes
           \overline{\wedge^{q_i}\widehat Q_i}\).
Write \(J_{i,i+1}\) for the tensor product of the two adjacent-slice
Gram operators, arranged in bond order. The independent
plaquette integration gives, on each bond, \(G_i^T\), with
\[
 G_i=\int dQ\,\chi_{R_i}(Q)\rho_i(Q)
    =\frac{1}{d_{R_i}}P_{R_i^*}(\rho_i).
\]
The same argument applies if the character is dualized.
The projector is central on the isotypic components and
positive semidefinite. The weight becomes
\[
 \tr\big[J_{0,1}\cdots J_{L-3,L-2}
                 (G_0^T\otimes\cdots\otimes G_{L-2}^T)\big].
\]
To evaluate it, start with \(A_0=\mathbf1\). At step \(i\), the
operator \(A_i\) is positive semidefinite and equivariant for the
conjugate bond representation. Hence \(A_iG_i^T=G_i^T A_i\) is
positive semidefinite. Set
\begin{equation}
 A_{i+1}=\tr_i\!\left[
       (A_iG_i^T\otimes\mathbf1)J_{i,i+1}\right].
\label{eq:laddertransfer}
\end{equation}
Cyclicity of the partial trace in bond \(i\) makes this a
partial trace of a positive sandwich. Equivariance of
\(J_{i,i+1}\) preserves the induction hypothesis. The final
trace \(\tr(A_{L-2}G_{L-2}^T)\) is nonnegative. Wilson
coefficients at nonnegative coupling give nonnegative sums of
these fixed-label weights.

\subsection{A temporal cylinder at strong coupling}
\label{sec:cylstrong}

For one flavour on an open-spatial cylinder with even temporal
extent, antiperiodic fermions and \(m=0\), all nonzero
occupation weights at \(\beta=0\) are nonnegative. In fact the
same sign argument applies at finite coupling to the full
representation sum of a sector consisting of saturated baryon
loops and a balanced remainder.

Embed the cylinder as an annulus. Let \(s_e\) be the scalar
signed hopping on the edge from its even to its odd endpoint.
Every plaquette has the bipartite matching sign
\(\prod_{\partial f}s_e=(-1)^{r_f-1}\), with \(2r_f\) its
boundary length. This also holds for the inner face of the
annulus. Along that temporal circle there are \(r_f\) backward
hops in the even-to-odd matrix and one antiperiodic seam,
giving \((-1)^{r_f+1}\). Multiplying the face identities inside
a simple cycle \(C\) and using Euler's relation gives
\((-1)^{r_C-1}\prod_{e\in C}s_e=(-1)^{I(C)}\), with \(I(C)\)
the number of enclosed lattice sites. In particular this
identity holds for a temporal winding cycle. These are the
usual staggered baryon signs \cite{GU} in matching notation.

Each baryon loop uses all \(N\) colours at its sites.
No occupied edge of the remainder can cross its contour.
Massless saturation implies equal numbers of even and odd
sites in its interior, so \(I(C)\) is even. Its sign to the
\(N\)-th power is therefore positive. The balanced remainder
has identical occupations in the two chiral blocks and
contributes a modulus square in a positive gauge measure.
At \(\beta=0\) the one-flavour selection rule of
Appendix~\ref{app:pieri} leaves exactly these possibilities.
The argument uses the antiperiodic temporal seam and open space.

On an open rectangle, a separate positive class in \(\SU(2)\)
has no partial overlap of contours between the two chiral
coverings. Each covering consists of doubled dimers and simple
even loops. If the contours are disjoint, nested or coincident,
first fuse coincident characters. The remaining contours separate
regions. Orthogonality enforces a common representation inside
each region, and the integral at each separating contour is
a nonnegative fusion multiplicity. The signs of the loops are
positive by the same face argument and massless saturation.

\subsection{An open colour counterexample and its regrouping}
\label{sec:opencounter}

On the open \(4\times4\) lattice use the two contours specified by
the plaquette interiors in Table~\ref{tab:open-geometry}. Columns
in both parts of the table have spatial coordinates \(x=0,1,2\).
Take \(A\) counterclockwise and \(B\) clockwise. In each chiral
block use alternating occupations \(1,N-1\) around its contour,
chosen to give the fundamental trace in the indicated orientation.
Fill the unused outer column by two temporal dimers of occupation \(N\).
Factoring an alternating matching and expanding
\(\det(1+zU_C)\) gives the desired trace. Both loop factors have
positive relative signs on this open lattice. Use \(f\) and
\(\bar f\) for the fundamental and its dual, \(D=N^2-1\), and
\(A_d\) for the adjoint representation.
\begin{table}[htbp]
 \centering
 \begin{tabular}{c ccc @{\qquad} ccc}
 \toprule
 &\multicolumn{3}{c}{Contour interiors}&
                 \multicolumn{3}{c}{Plaquette representations}\\
 \(t\)&0&1&2&0&1&2\\
 \midrule
 0&\(A\)&\(A,B\)&\(B\)&\(\bar f\)&\(a\)&\(f\)\\
 1&\(A\)&neither&\(B\)&\(\bar f\)&\(b\)&\(f\)\\
 2&\(A\)&\(A,B\)&\(B\)&\(\bar f\)&\(c\)&\(f\)\\
 \bottomrule
 \end{tabular}
 \caption{Open counterexample. The entries in the contour columns
 give the interiors of the two boundaries.}
 \label{tab:open-geometry}
\end{table}

Fusion within the two side strips and their projection on the
two traces contributes \(N^{-6}\). Gauge fixing the vertical
links and the first horizontal link of the central strip leaves
three independent face variables \(W,O,V\). The two residual
loop words are \(WV\) and \(OV^\dagger O^\dagger W^\dagger\).
The central labels belong to \(\{\mathbf{1},A_d\}\) by
\(f\otimes\bar f=\mathbf{1}\oplus A_d\). At \(a=\mathbf{1}\), integrating
\(W\) gives \(1/N\) times the trace of \(VOV^\dagger O^\dagger\).
The double adjoint projection is
\begin{equation}
 \int dO\,dV\,\chi_{A_d}(O)\chi_{A_d}(V)
             \chi_f(VOV^\dagger O^\dagger)=-\frac{1}{ND}.
\label{eq:adjcomm}
\end{equation}
It follows by applying the adjoint Haar projector to
\(V O^\dagger V^\dagger\) and then using
\(|\chi_f(O)|^2=1+\chi_{A_d}(O)\).
The eight coefficients, with Wilson weights factored out, are
\[
 \begin{array}{c|rrrr}
 (b,c)&(\mathbf{1},\mathbf{1})&(\mathbf{1},A_d)&(A_d,\mathbf{1})&(A_d,A_d)\\ \hline
 N^8{\cal W}_{\mathbf{1} bc}&1&1&1&-1/D\\
 N^8{\cal W}_{A_d bc}&1&1&-1/D&1/D^2 .
 \end{array}
\]
In the second row, projecting \(W\) onto the adjoint replaces
the singlet projection by its complementary projector divided by \(D\).
For \((a,b,c)=(\mathbf{1},A_d,A_d)\) the coefficients are
\(-1/768\) for \(\SU(2)\) and \(-1/52488\) for \(\SU(3)\).
Summing the middle label at fixed \(a,c\) gives a positive
weight, since \(0\leq w_{A_d}<D w_{\mathbf{1}}\) at finite Wilson coupling.
For \(F\) flavours, total occupations \(1,NF-1\) on alternating
edges force exactly one flavour per block to carry its loop.
All \(F^2\) flavour assignments give the same colour integral.

This example also gives an obstruction to uniformly bounded
microscopic regrouping. Dilate each face to an \(L\times L\)
square with \(L\) odd. Extend the alternating loops along the
subdivided edges. An old dimer uses a matching of the \(L+1\)
vertices on its edge. Pair the \(L-1\) internal sites of unused
edges and the \((L-1)^2\) sites inside each face in pairs and
fill them by colour-singlet dimers. Each coarse face then has
a constant representation, forced by orthogonality on its
internal links. Fusion gives the positive factor
\(d_R^{-(L^2-1)}\) on that face. A sum over fewer than \(L^2\)
microscopic labels at fixed exterior labels leaves at least
one fixed label in each face. Orthogonality pins every summed
label, so the sign survives. Compression of an entire
constant-representation domain is compatible with this bound.

\paragraph{A sector with all flavours active in \(\SU(2)\).}
In the same open geometry use total occupation \(F\) on every
edge of each loop. A flavour can carry the loop or one of its
two alternating doubled-dimer matchings. The two dimer options
occur equally often, so the sum in one chiral block is
\[
 P_F(X)=\sum_{r=0}^{\lfloor F/2\rfloor}
 \frac{F!}{(r!)^2(F-2r)!}X^{F-2r},\qquad X=\chi_{1/2}(U_C).
\]
Choose the six side spins \(s=F/2\) to select the unique term
where all flavours carry the loop. With \(a=0\) the resulting
coefficient is \((F+1)^{-7}\) times the commutator integral in
spin \(s\) projected onto the central spins \(b,c\).
Write \(x=\sin^2\theta_O,\ y=\sin^2\theta_V\), and
\(z=1-(\mathbf n_O\cdot\mathbf n_V)^2\).
The commutator character is \(U_F(1-2xyz)\) in terms of the
Chebyshev polynomial of the second kind. The projection at
\(c=F\) selects its term \((-4)^F x^F y^F z^F\).
Using \(x=(3-\chi_1(O))/4\) and
\(\langle z^F\rangle=4^F(F!)^2/(2F+1)!\) gives
\begin{align}
 {\cal W}(F,F)
 &=\frac{(-1)^F}{(F+1)^7(2F+1)\binom{2F}{F}},&
 {\cal W}(F-1,F)
 &=\frac{(-1)^{F-1}}{(F+1)^7\binom{2F}{F}} .
\label{eq:allflavour}
\end{align}
The first is negative for odd \(F\) and the second for even \(F\).
For \(F=2\) the latter gives \(-1/13122\).
At fixed \(c=F\), the sum over \(b\) with Wilson coefficients
replaces its character by \(B(O)\). The remaining radial integral
is proportional to \(\int dO\,B(O)\sin^{2F}\theta_O>0\).

\subsection{Full representation sums on the torus}
\label{sec:torussigns}

The fully summed weights can be negative for both groups on a
\(4\times4\) torus with antiperiodic temporal fermions.
The two mechanisms can be exhibited in closed form.

\paragraph{Colour sign in \(\SU(2)\).}
The first chiral covering has a spatial loop along \(t=0\).
Fill the other rows by doubled spatial dimers joining \(x=0,1\)
and \(x=2,3\). The second loop starts at \((0,1)\).
In the columns \(x=0,1,2,3\) take \(1,1,3,3\) positive temporal
steps, respectively, followed in each column by one positive
spatial step. The remaining dimers join \((0,3)\) to \((0,0)\)
and \((1,0)\) to \((1,1)\). The windings are \((1,0)\)
and \((1,2)\), and the two staggered loop signs multiply to
\(+1\). The contours meet at \((2,0)\) and \((3,0)\) and
divide the plaquettes into two disks of eight faces each.
Their spins \(j,k\) are constant, with \(|j-k|=1/2\).

For the reduced two-vertex graph denote the two arcs of the first
loop by \(a,b\) and of the second by \(c,d\), with \(a,c\)
oriented from the first intersection to the second. The two
face words are \(adb^{-1}c^{-1}\) and \(bca^{-1}d^{-1}\).
It is enough to put \(k=j+1/2\), since exchanging the two faces
preserves the Wilson traces. Let \(C:V_k\to V_j\otimes V_{1/2}\)
be the real isometric Clebsch--Gordan map and \(P=CC^\dagger\).
Each link gives a factor \(d_k^{-1}\).
For fixed spin-\(j\) indices \(m,n\), set \(M_{uv}=P_{mu,nv}\).
The two vertex sums have contractions
\(M_{uv}M_{\alpha\gamma}\epsilon_{v\alpha}\epsilon_{u\gamma}\) and
\(M_{u\alpha}M_{v\gamma}\epsilon_{v\alpha}\epsilon_{u\gamma}\), respectively,
summed over the displayed and magnetic indices.
The antisymmetric tensor identity gives opposite factors
\(\pm(\sum_{m,n}(\tr M)^2-\tr P^2)=\pm d_k/d_j\),
using \(\tr_{1/2}P=(d_k/d_j)\mathbf1\).
The two disk fusions give \(d_j^{-7}d_k^{-7}\), so the full
coefficient is \(-1/(d_jd_k)^9\).

For \(F\) flavours, alternating total occupations \(1,2F-1\)
force one active flavour per block, producing \(F^2\) copies
of the coefficient. For homogeneous Wilson coupling the exact
sum is
\begin{equation}
 \widetilde{\cal W}^{(2)}_F
 =-2F^2\sum_{n\geq0}
 \frac{[w_{n/2}w_{(n+1)/2}]^8}{[(n+1)(n+2)]^9}<0
 \quad(\beta>0).
\label{eq:torus2}
\end{equation}
The first term is \(-F^2(\beta/2)^8/256+O(\beta^{10})\).

\paragraph{Spatial winding sign in \(\SU(3)\).}
Use the spatial matching \((0,1),(2,3)\) in every time slice
in both blocks, with total occupation \(3F\) per selected link.
In the first block at \(t=0\) prescribe total \(3F-3\) on
each matching edge and three on each alternate edge.
With formal variables \(u,v\) on the alternate links the
row block is
\(
 \left(\begin{smallmatrix}U_0&-uU_3^\dagger\\
                       -vU_1^\dagger&U_2\end{smallmatrix}\right)
\).
Its determinant is \(\det(1-uv\,\Omega^\dagger)\), with
\(\Omega=U_0U_1U_2U_3\). The required coefficient in its
\(F\)-th power is minus the character combination
\[
 \binom{F+2}{3}
 +\frac{F(F^2-1)}3\chi_{\mathbf8}(\Omega)
 +\binom F3\chi_{\overline{\mathbf{10}}}(\Omega).
\]
It follows from the coefficient of \(z^3\) in
\((1+z\chi_{\mathbf3}+z^2\chi_{\overline{\mathbf3}}+z^3)^F\)
and the overall sign \((-1)^3\).
At \(F=1\) this is the familiar odd-colour spatial baryon
winding sign \cite{GU}.

Cutting along the spatial row gives the pure-gauge cylinder
kernel \(\sum_R (w_R/d_R)^{16}|\chi_R(\Omega)|^2\).
For \(R=(p,q)\), the diagonal fusion multiplicities with
\(\mathbf8,\overline{\mathbf{10}}\) are
\(\mathbf1_{p>0}+\mathbf1_{q>0}\) and
\(\mathbf1_{p>0}\mathbf1_{q>0}\), respectively.
The first follows by counting the Pieri channels in
\(R\otimes\mathbf3\) and subtracting the singlet contribution.
For the second, conjugation exchanges \(\overline{\mathbf{10}}\)
and \(\mathbf{10}\) in \(R\otimes R^*\). The horizontal
three-box Pieri strip for \(\mathbf{10}\) permits the determinant
column precisely when \(p,q>0\).
Thus, with \(c_R=w_R/d_R\),
\begin{align}
 \widetilde{\cal W}^{(3)}_F
 =-\sum_{p,q\ge0}c_{p,q}^{16}
 \bigg[&\binom{F+2}{3}
 +\frac{F(F^2-1)}3(\mathbf1_{p>0}+\mathbf1_{q>0})\notag\\
 &+\binom F3\mathbf1_{p>0}\mathbf1_{q>0}\bigg]<0 .
\label{eq:torus3}
\end{align}
This includes \(\beta=0\), where it equals
\(-\binom{F+2}{3}\). The signs of
Eqs.~\eqref{eq:torus2} and \eqref{eq:torus3} also persist
with positive inhomogeneous couplings, with the corresponding
products over the plaquettes. In \(\SU(2)\) the minus arises
in the colour recoupling. In the \(\SU(3)\) example it originates
in the fermion sign of the winding.

\subsection{Finite checks with open space}
\label{sec:openchecks}

For one \(\SU(2)\) flavour on a lattice at most three sites wide
with open space, every plaquette meets a spatial-boundary
temporal link. The boundary link imposes \(j\leq1\).
The centre constraint fixes the face parities once the exterior
spin is zero. Odd faces carry \(j=1/2\), and even faces can
carry \(0,1\). Factoring the corresponding \(w_{1/2}\) and
\(w_0\) leaves a multi-affine polynomial in
\(r_p=w_p(1)/w_p(0)\in[0,3]\).
If \(C_D\) is the coefficient with spin one on the subset \(D\)
of even faces, its corner value at the subset \(S\) set to
\(r_p=3\) is \(\sum_{D\subseteq S}3^{|D|}C_D\).
Checking all corners therefore certifies the sign for all
nonnegative, possibly inhomogeneous Wilson couplings.
The exact Clebsch--Gordan enumeration gives the following counts
for the pairs of chiral occupations up to exchange satisfying
the centre constraint. All normalized corners were positive.
\begin{center}
\begin{tabular}{lrrr}
\toprule
Lattice & Occupation pairs & Corners & Negative \(C_D\)\\
\midrule
\(2\times6\) temporal cylinder & \(9\,312\) & \(137\,546\) & \(0\)\\
\(3\times4\) temporal cylinder & \(43\,031\) & \(1\,614\,321\) & \(440\)\\
\(3\times6\) open rectangle & \(161\,028\) & \(18\,691\,196\) & \(0\)\\
\bottomrule
\end{tabular}
\end{center}
An explicit member of the negative fixed-label sectors on the
\(3\times4\) cylinder has coefficient \(-1/432\). Table~\ref{tab:cyl-witness}
specifies its occupations \((k_e,n_e)\) and plaquette spins, ordered
by the initial spatial coordinate within each block. On the only
two-channel link, the temporal wrap at \(x=1\), the matter-spin
contributions are \(1/432\) and \(-1/216\) for spin zero and one.
The occupations form one loop in each chiral block. Alternating
total occupations \(1,2F-1\) on these loops preserve the fixed-label
minus with a factor \(F^2\).

\begin{table}[htbp]
\centering
\begin{tabular}{c cc @{\quad} ccc @{\quad} cc}
\toprule
 & \multicolumn{2}{c}{Spatial links} & \multicolumn{3}{c}{Temporal links}
 & \multicolumn{2}{c}{Plaquette spins}\\
\(t\)&\(x=0\)&\(1\)&\(x=0\)&\(1\)&\(2\)&\(x=0\)&\(1\)\\
\midrule
0 & \((0,0)\)&\((1,0)\)&\((1,1)\)&\((0,1)\)&\((1,0)\)&\(1\)&\(\tfrac12\)\\
1 & \((1,1)\)&\((0,1)\)&\((0,0)\)&\((0,0)\)&\((1,1)\)&\(0\)&\(0\)\\
2 & \((1,1)\)&\((0,1)\)&\((1,1)\)&\((1,0)\)&\((0,1)\)&\(1\)&\(\tfrac12\)\\
3 & \((0,0)\)&\((1,0)\)&\((1,1)\)&\((1,1)\)&\((1,1)\)&\(1\)&\(1\)\\
\bottomrule
\end{tabular}
\caption{A negative fixed-spin coefficient on the open-spatial
\(3\times4\) cylinder. Temporal links wrap from \(t=3\) to \(t=0\).}
\label{tab:cyl-witness}
\end{table}

For one \(\SU(3)\) flavour the exact leading-order enumeration
on the open \(3\times4\) rectangle gives positive coefficients
for all \(20\,706\) unordered occupation pairs. In this check
the exterior triality fixes the lowest label on each face to
\(\mathbf{1},\mathbf3\), or \(\overline{\mathbf3}\). The result is a
small-\(\beta\) check. The ladder proof also gives the fixed-label
positivity observed on the open \(2\times3\) three-colour strip.
The sign of the full sum on general open-spatial lattices
remains undetermined.

\end{document}